\documentclass[10pt,letterpaper,twocolumn,pra,aps,superscriptaddress,
amsmath,amssymb,floatfix]{revtex4-2}
\usepackage{graphicx}
\usepackage{bm}
\usepackage{booktabs}
\usepackage[colorlinks=true,allcolors=blue]{hyperref}

\begin{document}

\title{Low-Frequency Spectral Variational Quantum Solver for Poisson Equations}

\author{Shan Jin}
\email{jinshan1530@gmail.com}
\affiliation{State Key Laboratory of Surface Physics, Institute of
Nanoelectronics and Quantum Computing, and Department of Physics, Fudan
University, Shanghai 200433, China}
\affiliation{Yangtze Delta Industrial Innovation Center of Quantum Science and
Technology, Suzhou 215000, China}
\affiliation{Institute of Fundamental and Frontier Sciences, University of
Electronic Science and Technology of China, Chengdu, Sichuan, 611731, China}
\affiliation{Key Laboratory of Quantum Physics and Photonic Quantum Information,
Ministry of Education, University of Electronic Science and Technology of China,
Chengdu 611731, China}

\author{Yuchen He}
\affiliation{Yangtze Delta Industrial Innovation Center of Quantum Science and
Technology, Suzhou 215000, China}
\affiliation{China Telecom Quantum Information Technology Group Co., Ltd., Hefei
230031, China}

\author{Dan Wang}
\affiliation{Yangtze Delta Industrial Innovation Center of Quantum Science and
Technology, Suzhou 215000, China}

\author{Xiaoting Wang}
\email{xiaoting@uestc.edu.cn}
\affiliation{Institute of Fundamental and Frontier Sciences, University of
Electronic Science and Technology of China, Chengdu, Sichuan, 611731, China}
\affiliation{Key Laboratory of Quantum Physics and Photonic Quantum Information,
Ministry of Education,
 University of Electronic Science and Technology of China, Chengdu 611731,
China}

\date{\today}

\begin{abstract}
We propose a low-frequency spectral variational quantum solver for the Poisson
equation that performs the optimization directly in the sine eigenbasis.
Exploiting the characteristic high-frequency suppression of Poisson solutions,
we construct a frequency-domain ansatz that concentrates variational resources
on the dominant low-frequency modes while retaining access to higher-frequency
corrections. Two quantum discrete sine transforms based on the quantum Fourier
transform (QFT) map the optimized spectral state to physical space, providing
complementary deterministic and postselected implementations. Truncating the QFT
further reduces the gate count per attempt in the postselected circuit, and we
bound the resulting error in the corrected output state. The spectral
formulation also simplifies objective evaluation: the Poisson-operator
expectation value can be obtained directly from computational-basis measurements
in its eigenbasis, avoiding explicit operator decomposition. Numerical
comparisons with representative physical-space ansatzes show that the spectral
ansatz reaches high fidelity in fewer iterations at comparable two-qubit gate
counts and achieves higher final fidelity at comparable parameter counts.

\end{abstract}

\maketitle

\section{Introduction}
\label{sec:introduction}

Quantum computing provides new computational capabilities by exploiting quantum
superposition, interference, and entanglement. Representative algorithms,
including Shor's factoring algorithm~\cite{shor_algorithm_1, shor_algorithm_2},
Grover's search algorithm~\cite{grover_search, amplitude_ap_grover,
amplitude_ap_Brassard, fixed-point_search}, and quantum linear-system
algorithms~\cite{HHL, HHL_childs}, exhibit polynomial or exponential advantages
over their best-known classical counterparts under suitable input models.
Meanwhile, continued progress in quantum processors has enabled increasingly
complex experimental demonstrations and provided evidence of quantum
computational advantage for specialized
tasks~\cite{google_supremacy_random_sampling, pan_boson_sampling, google_OTOC}.
Beyond these algorithmic advances, quantum computing is also being actively
explored for practical applications in quantum
chemistry~\cite{quantum_chemistry_Peruzzo2014, quantum_chemistry_Kandala2017,
quantum_chemistry_google}, finance~\cite{quantum_finance_Woerner2019,
quantum_finance_ORUS2019100028, quantum_finance_Stamatopoulos2020},
optimization~\cite{QAOA_farhi2014, QAOA_PhysRevX.10.021067}, and differential
equations~\cite{ODE_Berry_2014, PDE_Cao_2013, PDE_PhysRevA.93.032324,
PDE_Childs2021highprecision, PDE_nonlinear_liu, PDE_PhysRevLett.133.230602}.

Partial differential equations (PDEs) are fundamental to the mathematical
description of physical and engineering systems, and their efficient numerical
solution is central to scientific computing~\cite{5391985}. The Poisson equation
is a particularly important example, with applications in
electrostatics~\cite{doi:10.1126/science.7761829, doi:10.1073/pnas.181342398},
computational fluid dynamics~\cite{chorin1968numerical, KIM1985308}, and
Markov-chain analysis~\cite{0e8c7430-9894-3a02-8673-088ee3457aae, Glynn_1994}. A
standard finite-difference discretization of a $d$-dimensional Poisson equation
with $N$ interior points along each spatial direction produces a sparse linear
system $A\bm{u}=\bm{f}$ of dimension $N^d\times N^d$. The rapid growth of the
number of unknowns with $d$ makes high-dimensional and high-resolution problems
computationally demanding and has motivated a variety of quantum approaches to
PDE solving.

A direct quantum strategy is to combine finite-difference discretization with a
quantum linear-system algorithm and prepare a state proportional to
$A^{-1}\bm{f}$~\cite{HHL, HHL_childs, ODE_Berry_2014, PDE_Cao_2013,
PDE_PhysRevA.93.032324, PDE_Childs2021highprecision, PDE_nonlinear_liu}.
Although this approach can provide favorable asymptotic scaling under suitable
assumptions, its practical implementation faces several obstacles. First,
HHL-type algorithms require deep coherent circuits for Hamiltonian simulation,
phase estimation, and eigenvalue inversion. Second, general-purpose solvers for
sparse matrices require efficient access to the operator through sparse-access
oracles or a block encoding~\cite{quantum_simulation_Berry2007,
quantum_simulation_7354428, quantum_simulation_PhysRevLett.118.010501,
quantum_simulation_Low2019hamiltonian}. Constructing such access models
efficiently can itself introduce substantial implementation overhead. Third, the
spectral condition number of the discretized Poisson operator scales as $N^2$.
Since practical simulations often require large $N$, this condition-number
dependence can significantly increase the required quantum resources~\cite{HHL,
HHL_childs}. Cao \emph{et al.}~\cite{PDE_Cao_2013} use the sine eigenbasis to
simulate evolution under the discrete Poisson operator without a sparse-access
oracle. Their solver still requires phase estimation and controlled rotations
for eigenvalue inversion. With the rotation scale proportional to the smallest
eigenvalue, the worst-case success probability before amplitude amplification is
of order $\kappa(A)^{-2}$, where $\kappa(A)$ is the spectral condition number.
The inversion acts across the full spectrum without using high-frequency
attenuation to concentrate circuit resources on low-frequency modes.

To alleviate these implementation demands and make quantum PDE solvers more
compatible with near-term hardware, variational quantum algorithms have been
proposed for the Poisson equation and related
PDEs~\cite{vqa_pde_PhysRevA.104.022418,vqa_pde_PhysRevA.108.032418,
vqa_pde_energy,vqa_pde_nonlinear}. These methods prepare variational states on
the spatial grid. Their circuit and measurement designs exploit operator
structure, but the low-frequency concentration of the Poisson solution does not
guide the choice of which sine modes their variational gates populate. In the
spatial-grid basis, the discretized Poisson operator $A$ has off-diagonal
entries that couple neighboring grid points. The variational Poisson solvers in
Refs.~\cite{vqa_pde_PhysRevA.104.022418,vqa_pde_PhysRevA.108.032418,
vqa_pde_energy} use operator decompositions to estimate terms involving $A$.

Motivated by these limitations, we propose a low-frequency spectral variational
quantum solver for the $d$-dimensional Poisson equation. In the sine eigenbasis,
a circuit $V(\bm{\alpha})$ prepares a trainable superposition over the dominant
low-frequency modes, while a correction circuit $U(\bm{\theta})$ improves the
expressivity of the ansatz and retains access to higher-frequency components. We
map the optimized spectral state to physical space with a quantum discrete sine
transform (QDST). We give two implementations based on the quantum Fourier
transform (QFT). The deterministic QDST is exact and uses $O(dn^2)$ gates for
$n=\log_2(N+1)$ data qubits per coordinate. The postselected circuit avoids the
auxiliary basis changes. With the full QFT, it returns the exact transform of
the valid component upon success. For a fixed input with nonzero valid weight,
truncating the QFT to the cutoff in Sec.~\ref{sec:resource_analysis} keeps the
returned state within trace distance $\epsilon$ of the full-QFT output using
$O\!\left(dn\log(dn/\epsilon)\right)$ gates per attempt. The variational
formulation avoids Hamiltonian simulation, phase estimation, and eigenvalue
inversion. Since the Poisson operator is diagonal in the sine basis, its
expectation can be estimated by computational-basis measurements of the spectral
state before the QDST. We compare the spectral ansatz with physical-space
ansatzes for Gaussian, discontinuous checkerboard, and mixed-frequency sources
in two dimensions and a linear source in three dimensions. Across these tests,
the spectral ansatz reaches high fidelity in fewer iterations at comparable
two-qubit gate counts and achieves higher final fidelity at comparable parameter
counts.

\section{Problem statement and spectral structure}
\label{sec:problem_statement}

We consider the Poisson equation with homogeneous Dirichlet boundary conditions
and establish the spectral property that motivates the variational construction
developed in the next section. Throughout this work, $\bm{j}$ denotes a
physical-space grid index, $\bm{k}$ denotes a sine-mode index, and quantities in
the sine-basis representation are marked by a tilde.

\subsection{Discrete Poisson equation}
\label{subsec:discrete_poisson}

Let $\Omega=(0,1)^d$ be a $d$-dimensional domain. We consider
\begin{equation}
    -\Delta u(\bm{x})=f(\bm{x}),
    \qquad
    \bm{x}\in\Omega,
    \label{eq:continuous_poisson}
\end{equation}
with the homogeneous Dirichlet boundary condition
\begin{equation}
    u(\bm{x})=0,
    \qquad
    \bm{x}\in\partial\Omega.
    \label{eq:dirichlet_boundary}
\end{equation}
Here $\bm{x}=(x_1,\ldots,x_d)$, $f$ is the source function, and $u$ is the
solution. The negative sign makes the corresponding discrete operator positive
definite.

We discretize each spatial direction using $N$ interior grid points with spacing
$h=1/(N+1)$, and define $[N]\equiv\{0,1,\ldots,N-1\}$. A $d$-dimensional grid
index is written as $\bm{j}=(j_1,\ldots,j_d)\in[N]^d$, with the corresponding
physical coordinate $x_{j_\ell}=(j_\ell+1)h$ and $\ell=1,\ldots,d$. The
discretized solution and source are denoted by
\begin{equation}
    u_{\bm{j}}
    \approx
    u(x_{j_1},\ldots,x_{j_d}),
    \qquad
    f_{\bm{j}}
    =
    f(x_{j_1},\ldots,x_{j_d}).
\end{equation}

Using the standard second-order finite-difference discretization,
Eq.~\eqref{eq:continuous_poisson} becomes
\begin{equation}
    A\bm{u}=\bm{f},
    \label{eq:discrete_poisson}
\end{equation}
where $\bm{u},\bm{f}\in\mathbb{R}^{N^d}$. In one dimension, the discrete
negative Laplacian is
\begin{align}
A_1
=
\frac{1}{h^2}
\begin{pmatrix}
2 & -1 & 0 & \cdots & 0 \\
-1 & 2 & -1 & \ddots & \vdots \\
0 & -1 & 2 & \ddots & 0 \\
\vdots & \ddots & \ddots & \ddots & -1 \\
0 & \cdots & 0 & -1 & 2
\end{pmatrix}.
\label{eq:one_dimensional_laplacian}
\end{align}
The $d$-dimensional operator has the Kronecker-sum form
\begin{equation}
    A
    =
    \sum_{\ell=1}^{d}
    I_N^{\otimes(\ell-1)}
    \otimes
    A_1
    \otimes
    I_N^{\otimes(d-\ell)},
    \label{eq:d_dimensional_laplacian}
\end{equation}
where $I_N$ is the $N\times N$ identity matrix.

In a quantum representation, for $\bm f\ne\bm 0$, the normalized physical-space
solution can be encoded as
\begin{equation}
    |u\rangle
    =
    \frac{1}{\|\bm{u}\|}
    \sum_{\bm{j}\in[N]^d}
    u_{\bm{j}}|\bm{j}\rangle,
    \label{eq:physical_solution_state}
\end{equation}
where $|\bm{j}\rangle=|j_1\rangle\otimes\cdots\otimes|j_d\rangle$. The central
question is therefore how to prepare an accurate approximation to this state
with a circuit whose resources remain practical as $N$ and $d$ increase.

\subsection{Sine-basis diagonalization and low-frequency structure}
\label{subsec:spectral_structure}

Under homogeneous Dirichlet boundary conditions, the discrete Laplacian has an
analytically known sine eigenbasis. For $j,k\in[N]$, define
\begin{equation}
    s_j^{(k)}
    =
    \sqrt{\frac{2}{N+1}}
    \sin\left[
        \frac{\pi(j+1)(k+1)}{N+1}
    \right].
    \label{eq:one_dimensional_sine_mode}
\end{equation}
The vectors $\bm{s}^{(k)}=(s_0^{(k)},\ldots,s_{N-1}^{(k)})^{\mathsf T}$ form an
orthonormal basis of $\mathbb{R}^N$ and satisfy
$A_1\bm{s}^{(k)}=\lambda_1^{(k)}\bm{s}^{(k)}$, with
\begin{equation}
    \lambda_1^{(k)}
    =
    \frac{4}{h^2}
    \sin^2\left[
        \frac{\pi(k+1)}
        {2(N+1)}
    \right].
    \label{eq:one_dimensional_eigenvalue}
\end{equation}

We introduce the discrete sine transform matrix $\mathcal{S}$, whose entries are
defined as $\mathcal{S}_{j,k}=s_j^{(k)}$ with $j,k\in[N]$. Since $\mathcal{S}$
is orthogonal, $\mathcal{S}^{\mathsf T}\mathcal{S} = I_N$ and
$\mathcal{S}^{\mathsf T} A_1\mathcal{S} =\Lambda_1$, where
\begin{equation}
    \Lambda_1
    =
    \operatorname{diag}
    \left(
        \lambda_1^{(0)},
        \ldots,
        \lambda_1^{(N-1)}
    \right).
\end{equation}

The tensor-product structure of Eq.~\eqref{eq:d_dimensional_laplacian}
immediately extends this diagonalization to $d$ dimensions. Defining
$\mathcal{S}_d=\mathcal{S}^{\otimes d}$, we obtain
\begin{equation}
    \widetilde{A}
    \equiv
    \mathcal{S}_d^{\mathsf T}
    A
    \mathcal{S}_d
    =
    \sum_{\ell=1}^{d}
    I_N^{\otimes(\ell-1)}
    \otimes
    \Lambda_1
    \otimes
    I_N^{\otimes(d-\ell)}.
    \label{eq:d_dimensional_diagonalization}
\end{equation}
Thus $\widetilde{A}$ is diagonal. For $\bm{k}
    =
    (k_1,\ldots,k_d)
    \in[N]^d$, the corresponding eigenvector is
\begin{equation}
    \bm{s}^{(\bm{k})}
    =
    \bm{s}^{(k_1)}
    \otimes\cdots\otimes
    \bm{s}^{(k_d)},
    \label{eq:d_dimensional_eigenvector}
\end{equation}
with eigenvalue
\begin{equation}
\begin{aligned}
    \lambda_{\bm{k}}
    =
    \sum_{\ell=1}^{d}
    \lambda_1^{(k_\ell)}
    =
    \frac{4}{h^2}
    \sum_{\ell=1}^{d}
    \sin^2\left[
        \frac{\pi(k_\ell+1)}
        {2(N+1)}
    \right].
\end{aligned}
    \label{eq:d_dimensional_eigenvalue}
\end{equation}

The physical- and sine-basis representations are related by $\widetilde{\bm{u}}
    =
    \mathcal{S}_d^{\mathsf T}\bm{u}$ and $\widetilde{\bm{f}}
    =
    \mathcal{S}_d^{\mathsf T}\bm{f}$. Equation~\eqref{eq:discrete_poisson}
therefore becomes
\begin{equation}
    \widetilde{A}
    \widetilde{\bm{u}}
    =
    \widetilde{\bm{f}},
\end{equation}
or, componentwise,
\begin{equation}
    \widetilde{u}_{\bm{k}}
    =
    \frac{
        \widetilde{f}_{\bm{k}}
    }{
        \lambda_{\bm{k}}
    },
    \qquad
    \bm{k}\in[N]^d.
    \label{eq:spectral_poisson_solution}
\end{equation}

Equation~\eqref{eq:spectral_poisson_solution} reveals the spectral structure
that we exploit in the quantum algorithm. Using $\frac{2}{\pi}x \leq \sin x\leq
x$ with $0\leq x\leq\frac{\pi}{2}$, the eigenvalues satisfy
\begin{equation}
    4
    \|\bm{k}+\bm{1}\|_2^2
    \leq
    \lambda_{\bm{k}}
    \leq
    \pi^2
    \|\bm{k}+\bm{1}\|_2^2,
    \label{eq:eigenvalue_bounds}
\end{equation}
where $\bm{1}=(1,\ldots,1)$. Hence
\begin{equation}
    \frac{1}{
        \pi^2
        \|\bm{k}+\bm{1}\|_2^2
    }
    \leq
    \frac{1}{\lambda_{\bm{k}}}
    \leq
    \frac{1}{
        4
        \|\bm{k}+\bm{1}\|_2^2
    }.
    \label{eq:inverse_eigenvalue_bounds}
\end{equation}
The Poisson solution therefore exhibits a characteristic high-frequency
suppression: relative to the source spectrum, components with large frequency
indices are attenuated by a factor scaling as
$\|\bm{k}+\bm{1}\|_2^{-2}$. For smooth or otherwise low-frequency-dominated
sources, this filtering leads to a solution whose dominant weight is
concentrated in the low-frequency sine modes.

The same spectrum also gives
\begin{equation}
    \lambda_{\min}(A)
    =
    \Theta(d),
    \qquad
    \lambda_{\max}(A)
    =
    \Theta(dN^2),
\end{equation}
and therefore
\begin{equation}
    \kappa(A)
    =
    \frac{
        \lambda_{\max}(A)
    }{
        \lambda_{\min}(A)
    }
    =
    \Theta(N^2).
    \label{eq:poisson_condition_number}
\end{equation}
Therefore, the condition number grows quadratically with the number of
discretization points along each spatial direction. For HHL-type solvers, the
worst-case probability of successful postselection after eigenvalue inversion
decreases as the grid is refined, so more repetitions may be needed. For a given
source, the success probability depends on its weights in the sine eigenbasis.

The same spectral structure also guides the design of our variational solver.
The stronger attenuation of high-frequency source components in
Eq.~\eqref{eq:inverse_eigenvalue_bounds} motivates preparing a superposition of
low-frequency sine modes first. A trainable correction then acts on the full
frequency registers to capture higher-frequency components that remain
significant for a given source. Since $\widetilde A$ is diagonal in the sine
basis, its contribution to the objective can also be estimated directly from
computational-basis measurements of the spectral state. The corresponding
frequency-domain variational ansatz is introduced in Sec.~\ref{sec:method}.

\section{Low-frequency spectral variational quantum solver}
\label{sec:method}

Motivated by the spectral structure established in
Sec.~\ref{sec:problem_statement}, we now construct a variational quantum solver
directly in the sine eigenbasis. The algorithm consists of three main
components. First, a structure-aware variational circuit prepares an
approximation to the solution in the frequency domain. Second, a quantum
discrete sine transform (QDST) maps the optimized spectral state to the
physical-space representation. Finally, an extended energy objective is
constructed such that its global minimum corresponds to the physical Poisson
solution while redundant amplitudes are penalized. Its operator expectation
value can be evaluated efficiently in the sine eigenbasis.

\subsection{Frequency-domain variational ansatz}
\label{subsec:frequency_ansatz}

The high-frequency suppression of the Poisson solution suggests that the
variational search should be performed in the sine eigenbasis rather than
directly in the physical-space basis. We choose $N+1=2^n$ and use $n$ data
qubits per coordinate. We construct the variational state as
\begin{equation}
    |\widetilde{\psi}(\bm{\alpha},\bm{\theta})\rangle
    =
    U(\bm{\theta})
    V(\bm{\alpha})
    |0\rangle^{\otimes dn},
    \label{eq:frequency_variational_state}
\end{equation}
where $V(\bm{\alpha})$ prepares the dominant low-frequency components and
$U(\bm{\theta})$ provides additional variational freedom. Each $n$-qubit
register spans the labels $[N+1]=\{0,\ldots,N\}$. Among them, the labels in
$[N]=\{0,\ldots,N-1\}$ correspond to
the valid sine modes of the discrete Poisson operator, while the additional
label $N$ is treated as redundant. Accordingly, the valid $d$-dimensional
spectral subspace is
\begin{equation}
    \mathcal{H}_{\mathrm{val}}
    =
    \operatorname{span}
    \left\{
        |\bm{k}\rangle:
        \bm{k}\in[N]^d
    \right\},
    \label{eq:valid_spectral_subspace}
\end{equation}
while
\begin{equation}
    \mathcal{H}_{\mathrm{red}}
    =
    \operatorname{span}
    \left\{
        |\bm{k}\rangle:
        \bm{k}\in[N+1]^d\setminus[N]^d
    \right\}
    \label{eq:redundant_subspace}
\end{equation}
contains all basis states with at least one redundant label.

The first circuit, $V(\bm{\alpha})$, incorporates the low-frequency prior. Let
$K_0\ll N$ denote the spectral cutoff retained in each spatial direction, and
define
\begin{equation}
    \Omega_{K_0}
    =
    \left\{
        \bm{k}:
        0\leq k_\ell<K_0,\;
        \ell=1,\ldots,d
    \right\}.
    \label{eq:low_frequency_region}
\end{equation}
The circuit $V(\bm{\alpha})$ is designed to prepare
\begin{equation}
    V(\bm{\alpha})
    |0\rangle^{\otimes dn}
    =
    \sum_{\bm{k}\in\Omega_{K_0}}
    c_{\bm{k}}(\bm{\alpha})
    |\bm{k}\rangle,
    \label{eq:low_frequency_preparation}
\end{equation}
with $\sum_{\bm{k}\in\Omega_{K_0}} |c_{\bm{k}}(\bm{\alpha})|^2=1$. Thus, before
the correction circuit is applied, the state is strictly supported on the
selected low-frequency region.

\begin{figure}[t]
    \centering
    \includegraphics[width=\columnwidth]{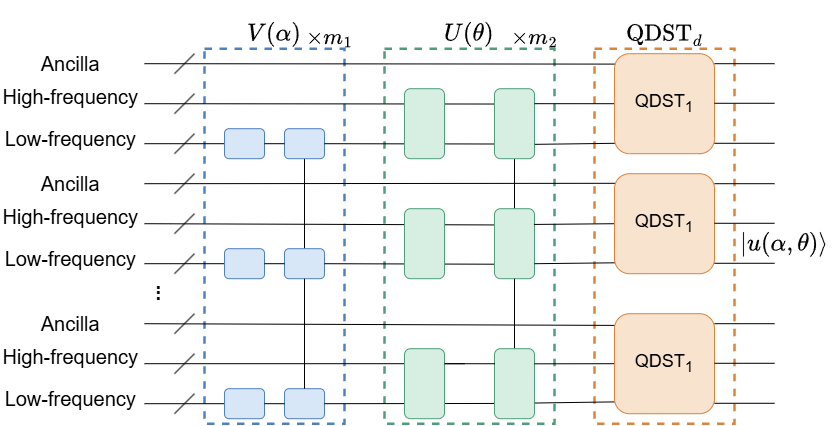}
    \caption{
    Circuit architecture of the proposed low-frequency spectral variational
quantum solver. Each spatial dimension is represented by a frequency register
containing low- and high-frequency sectors, together with the auxiliary
register(s) required by the QDST. The circuit $V(\bm{\alpha})$ prepares the
dominant low-frequency components, while $U(\bm{\theta})$ acts on the full
frequency registers to provide spectral corrections and inter-dimensional
correlations. The optimized spectral state is transformed to physical space
through
    $\mathrm{QDST}_d=\mathrm{QDST}_1^{\otimes d}$.
    }
    \label{fig:circuit_structure}
\end{figure}

Encoding $K_0$ modes requires only $n_K = \left\lceil\log_2 K_0 \right\rceil$
active qubits per spatial direction. In the simulations $K_0$ is a power of two,
so initializing the higher bits to zero restricts the register to the first
$K_0$ modes. For other cutoffs the active block must also exclude its unused bit
strings. As illustrated in Fig.~\ref{fig:circuit_structure}, each layer of
$V(\bm{\alpha})$ contains dimension-wise variational blocks acting on these
active qubits together with entangling operations between different spatial
registers. We use $m_1$ such layers.

The second circuit, $U(\bm{\theta})$, acts on the complete $dn$-qubit frequency
register. Its role is twofold: it improves the expressivity of the ansatz within
the dominant spectral sector and provides access to higher-frequency components
when the low-frequency preparation alone is insufficient. Each of its $m_2$
layers contains dimension-wise variational blocks acting on all $n$ qubits of
each spatial register, together with inter-register entangling operations. In
this way, $V(\bm{\alpha})$ supplies a structured low-frequency initialization,
whereas $U(\bm{\theta})$ refines this prior without restricting the optimization
to a fixed spectral cutoff.

Because $U(\bm{\theta})$ acts on the full embedded register, the resulting state
need not remain entirely inside $\mathcal{H}_{\mathrm{val}}$. We therefore write
\begin{equation}
    |\widetilde{\psi}(\bm{\alpha},\bm{\theta})\rangle
    =
    \sum_{\bm{k}\in[N]^d}
    \widetilde{\psi}_{\bm{k}}
    |\bm{k}\rangle
    \quad+
    \sum_{\bm{k}\notin[N]^d}
    \eta_{\bm{k}}
    |\bm{k}\rangle ,
    \label{eq:embedded_frequency_state}
\end{equation}
where the dependence on $(\bm{\alpha},\bm{\theta})$ is suppressed for brevity.
The total redundant weight is
\begin{equation}
    p_{\mathrm{red}}
    =
    \sum_{\bm{k}\in[N+1]^d\setminus[N]^d}
    |\eta_{\bm{k}}|^2,
    \label{eq:redundant_weight}
\end{equation}
so that
\begin{equation}
    \sum_{\bm{k}\in[N]^d}
    |\widetilde{\psi}_{\bm{k}}|^2
    =
    1-p_{\mathrm{red}}.
\end{equation}
We retain these amplitudes at the input to the QDST. Below we show how each
implementation acts on them and how they enter the objective.

\subsection{Quantum discrete sine transform}
\label{subsec:qdst}

We convert the valid spectral component to physical space both to evaluate the
source overlap during training and to return the optimized solution. The desired
$d$-dimensional transformation is
\begin{equation}
    \sum_{\bm{k}\in[N]^d}
    \widetilde{\psi}_{\bm{k}}
    |\bm{k}\rangle
    \longmapsto
    \sum_{\bm{j}\in[N]^d}
    \psi_{\bm{j}}
    |\bm{j}\rangle,
    \label{eq:qdst_target_mapping}
\end{equation}
where
\begin{equation}
\begin{aligned}
    \psi_{\bm{j}}
    =
    \sum_{\bm{k}\in[N]^d}
    \left[
        \prod_{\ell=1}^{d}
        \sqrt{\frac{2}{N+1}}
        \sin
        \left(
            \frac{
                \pi(j_\ell+1)(k_\ell+1)
            }{
                N+1
            }
        \right)
    \right]
    \widetilde{\psi}_{\bm{k}} .
\end{aligned}
    \label{eq:qdst_physical_coefficients}
\end{equation}
Since $\mathcal{S}_d=\mathcal{S}^{\otimes d}$, it is sufficient to construct the
one-dimensional transform and apply it independently to each spatial register.

\subsubsection{Exact deterministic construction}

For one spatial direction, the valid QDST is defined by
\begin{equation}
\begin{aligned}
    \mathrm{QDST}_1|k\rangle
    =
    \sum_{j=0}^{N-1}
    \sqrt{\frac{2}{N+1}}
    \sin
    \left(
        \frac{
            \pi(j+1)(k+1)
        }{
            N+1
        }
    \right)
    |j\rangle,
\end{aligned}
    \label{eq:one_dimensional_qdst_target}
\end{equation}
with $k\in[N]$.

To realize this transformation, we introduce one auxiliary qubit $a$ and define
$M=2(N+1)$. The joint basis
\begin{equation}
    |a\rangle_{a}|r\rangle,
    \qquad
    a\in\{0,1\},
    \quad
    r\in[N+1],
    \label{eq:joint_fourier_label}
\end{equation}
is identified with the $M$-dimensional computational basis through
$|a\rangle_{a}|r\rangle \equiv|a(N+1)+r\rangle$.

Let
\begin{equation}
    F_M|q\rangle
    =
    \frac{1}{\sqrt{M}}
    \sum_{x=0}^{M-1}
    e^{2\pi ixq/M}
    |x\rangle
    \label{eq:qft_definition}
\end{equation}
denote the $M$-dimensional quantum Fourier transform for $0\le q<M$.

We first apply an $X$ gate to the auxiliary qubit and a modular shift
$W_1|r\rangle=|r+1\bmod(N+1)\rangle$ to the work register. A valid input
$k\in[N]$ is thereby mapped to
\begin{equation}
    |0\rangle_{a}|k\rangle
    \longmapsto
    |1\rangle_{a}|q\rangle,
    \qquad
    q=k+1\in\{1,\ldots,N\},
    \label{eq:valid_shifted_label}
\end{equation}
whereas the redundant label is mapped as
$|0\rangle_{a}|N\rangle\longmapsto|1\rangle_{a}|0\rangle$. For $q=1,\ldots,N$,
define
\begin{equation}
    |s_q\rangle
    =
    \frac{
        |q\rangle-|M-q\rangle
    }{
        \sqrt{2}
    },
    \qquad
    |c_q\rangle
    =
    \frac{
        |q\rangle+|M-q\rangle
    }{
        \sqrt{2}
    },
    \label{eq:sine_cosine_states}
\end{equation}
together with the two unpaired states
\begin{equation}
    |c_0\rangle=|0\rangle,
    \qquad
    |c_{N+1}\rangle=|N+1\rangle.
\end{equation}
These states form a complete orthonormal basis of the $M$-dimensional space.

We introduce the basis transformation $T$ through
\begin{equation}
\begin{aligned}
    T|0\rangle_{a}|0\rangle
    &=
    |c_0\rangle, \ T|1\rangle_{a}|0\rangle
    =
    |c_{N+1}\rangle\\
    T|0\rangle_{a}|q\rangle
    &=
    |c_q\rangle, \
    T|1\rangle_{a}|q\rangle
    =
    |s_q\rangle,
    \ q=1,\ldots, N.
    \label{eq:basis_transformation_T}
\end{aligned}
\end{equation}
Thus, the valid shifted labels are mapped to the sine sector, whereas the
redundant shifted label belongs to the complementary sector. This type of basis
transformation is related to the standard Fourier-space construction of quantum
sine and cosine transforms~\cite{938674}.

The separation of the two sectors follows directly from their Fourier matrix
elements. For $p,q=1,\ldots,N$,
\begin{equation}
\begin{aligned}
    \langle c_p|F_M|s_q\rangle
    &=
    \frac{1}{2\sqrt{M}}
    \left[
        e^{2\pi ipq/M}
        -
        e^{-2\pi ipq/M}
    \right.
    \\
    &\qquad\left.
        +
        e^{-2\pi ipq/M}
        -
        e^{2\pi ipq/M}
    \right]
    =0.
\end{aligned}
    \label{eq:cosine_sine_no_coupling}
\end{equation}
The two unpaired states satisfy
\begin{equation}
    \langle c_0|F_M|s_q\rangle
    =
    \langle c_{N+1}|F_M|s_q\rangle
    =
    0.
    \label{eq:unpaired_no_coupling}
\end{equation}
Hence, the complementary sector does not couple to the sine sector under $F_M$.

Within the sine sector,
\begin{equation}
\begin{aligned}
    \langle s_p|F_M|s_q\rangle
    &=
    \frac{2i}{\sqrt{M}}
    \sin
    \left(
        \frac{2\pi pq}{M}
    \right)
    \\
    &=
    i
    \sqrt{\frac{2}{N+1}}
    \sin
    \left(
        \frac{\pi pq}{N+1}
    \right).
\end{aligned}
    \label{eq:qft_sine_block}
\end{equation}
Therefore the sine block of $F_M$ is exactly $i\mathcal{S}$.

The exact embedded QDST is consequently
\begin{equation}
    \widehat{\mathrm{QDST}}_1
    =
    \left(
        X_{a}\otimes W_1^\dagger
    \right)
    T^\dagger
    F_M
    T
    \left(
        X_{a}\otimes W_1
    \right).
    \label{eq:exact_qdst_definition}
\end{equation}
For every valid $k\in[N]$,
\begin{equation}
\begin{aligned}
    &\widehat{\mathrm{QDST}}_1
    |0\rangle_{a}|k\rangle \\
    =&
    i|0\rangle_{a}
    \sum_{j=0}^{N-1}
    \sqrt{\frac{2}{N+1}}
    \sin
    \left(
        \frac{
            \pi(j+1)(k+1)
        }{
            N+1
        }
    \right)
    |j\rangle .
\end{aligned}
    \label{eq:exact_qdst_valid_action}
\end{equation}
The global phase $i$ is physically irrelevant.

The redundant component need not remain unchanged under this construction. The
essential property is instead the absence of crosstalk into the valid physical
sector. After the basis transformation, the redundant shifted state belongs to
the complementary sector, which remains orthogonal to the sine sector under
$F_M$. Consequently,
\begin{equation}
    \Pi_{\mathrm{phys}}^{(1)}
    \widehat{\mathrm{QDST}}_1
    |0\rangle_{a}|N\rangle
    =
    0,
    \label{eq:exact_qdst_no_crosstalk}
\end{equation}
where $\Pi_{\mathrm{phys}}^{(1)}
    =
    |0\rangle\langle0|_{a}
    \otimes
    \sum_{j=0}^{N-1}
    |j\rangle\langle j|$ projects onto the valid one-dimensional physical output
subspace. The $d$-dimensional exact transform is
\begin{equation}
    \widehat{\mathrm{QDST}}_d
    =
    \widehat{\mathrm{QDST}}_1^{\otimes d}.
    \label{eq:d_dimensional_exact_qdst}
\end{equation}
Applying it to Eq.~\eqref{eq:embedded_frequency_state} gives
\begin{equation}
    \widehat{\mathrm{QDST}}_d
        |0\rangle_{a}^{\otimes d}
        |\widetilde{\psi}\rangle
    =
    i^d
    |0\rangle_{a}^{\otimes d}
    \sum_{\bm{j}\in[N]^d}
    \psi_{\bm{j}}
    |\bm{j}\rangle
    +
    |\chi_{\mathrm{red}}\rangle,
    \label{eq:d_dimensional_exact_output}
\end{equation}
with $\Pi_{\mathrm{phys}}^{(d)}
    |\chi_{\mathrm{red}}\rangle
    =
    0$, $\Pi_{\mathrm{phys}}^{(d)}
    =
    \left(
        \Pi_{\mathrm{phys}}^{(1)}
    \right)^{\otimes d}$.

Thus, the redundant amplitudes may evolve within the complementary sector but
cannot modify the physical coefficients in
Eq.~\eqref{eq:qdst_physical_coefficients}.

\subsubsection{Postselected construction}

We first derive the measurement and correction rules using a full QFT.
Section~\ref{subsec:truncation_accuracy} treats the same circuit with truncated
Fourier gates. The deterministic implementation requires both $T$ and
$T^\dagger$. Using one additional ancilla per coordinate, we construct the sine
kernel directly from the antisymmetric combination of the forward and inverse
Fourier transforms, thereby eliminating these basis transformations.

We first consider one spatial direction. After appending the Fourier ancilla $a$
in $|0\rangle_{a}$ and applying $W_1$, the embedded state can be written as
\begin{equation}
    |\phi\rangle
    \equiv
    |0\rangle_{a}
    \left(
        \sum_{q=1}^{N}
        \widetilde{\psi}_{q-1}|q\rangle
        +
        \eta_N|0\rangle
    \right).
    \label{eq:postselected_shifted_input}
\end{equation}
We introduce a second ancilla $b$ and prepare $|+\rangle_{b}$. The controlled
Fourier operation
\begin{equation}
    \mathcal{F}_{\mathrm c}
    =
    |0\rangle\langle0|_{b}
    \otimes F_M
    +
    |1\rangle\langle1|_{b}
    \otimes F_M^\dagger
    \label{eq:controlled_fourier_operation}
\end{equation}
is then applied. After a Hadamard gate on $b$, the joint state becomes
\begin{equation}
    \frac{1}{2}
    |0\rangle_{b}
    \left(
        F_M+F_M^\dagger
    \right)
    |\phi\rangle +
    \frac{1}{2}
    |1\rangle_{b}
    \left(
        F_M-F_M^\dagger
    \right)
    |\phi\rangle.
    \label{eq:fourier_sum_difference}
\end{equation}
Postselecting $b=1$ therefore realizes $\frac{1}{2}(
        F_M-F_M^\dagger)$. This is a linear combination of unitaries (LCU)
implementation of the antisymmetric Fourier
component~\cite{childs2012hamiltonian}.

For $q=1,\ldots,N$,
\begin{equation}
\begin{aligned}
    \left(
        F_M-F_M^\dagger
    \right)
    |q\rangle
    &=
    \frac{2i}{\sqrt{M}}
    \sum_{x=0}^{M-1}
    \sin
    \left(
        \frac{
            \pi qx
        }{
            N+1
        }
    \right)
    |x\rangle .
\end{aligned}
    \label{eq:fourier_difference_action}
\end{equation}
The amplitudes at $x=0$ and $x=N+1$ vanish automatically. Moreover,
$(F_M-F_M^\dagger)|0\rangle =0$,
so the redundant shifted amplitude is removed from the successful branch.

The $b=1$ component, before normalization, is
\begin{equation}
\begin{aligned}
    |\psi_{\mathrm{post}}^{(1)}\rangle
    =
    \frac{i}{2}
    \sum_{j=0}^{N-1}
    \psi_j
    \left(
        |0\rangle_{a}|j+1\rangle
        -
        |1\rangle_{a}|N-j\rangle
    \right),
\end{aligned}
    \label{eq:postselected_output}
\end{equation}
where
\begin{equation}
    \psi_j
    =
    \sum_{k=0}^{N-1}
    \sqrt{\frac{2}{N+1}}
    \sin
    \left(
        \frac{
            \pi(j+1)(k+1)
        }{
            N+1
        }
    \right)
    \widetilde{\psi}_k.
\end{equation}

The Fourier ancilla $a$ is then measured, and both outcomes are accepted. For
$a=0$, applying $W_1^\dagger$ gives the desired ordering $|j\rangle$. For $a=1$,
since $N=2^n-1$,
\begin{equation}
    X^{\otimes n}|N-j\rangle
    =
    |j\rangle,
\end{equation}
so a bitwise $X$ correction gives the same physical state up to a global phase.
Thus no additional postselection is required for the Fourier ancilla.

For a one-dimensional input with redundant amplitude $\eta_N$, the success
probability is
\begin{equation}
    p_{\mathrm{suc}}^{(1)}
    =
    \frac{1}{2}
    \left(
        1-|\eta_N|^2
    \right).
    \label{eq:one_dimensional_success_probability}
\end{equation}

The construction extends independently to all $d$ spatial registers. We
introduce one Fourier ancilla $a_\ell$ and one LCU ancilla $b_\ell$ for each
dimension and postselect
\begin{equation}
    b_1=b_2=\cdots=b_d=1.
\end{equation}
All measurement outcomes of the Fourier ancillas are accepted and corrected
according to
\begin{equation}
    a_\ell=0:
    \quad
    W_1^\dagger,
    \qquad
    a_\ell=1:
    \quad
    X^{\otimes n}.
    \label{eq:fourier_ancilla_corrections}
\end{equation}
For a full QFT in every direction, the total LCU success probability is
\begin{equation}
    p_{\mathrm{suc}}^{(d)}
    =
    2^{-d}
    \left(
        1-p_{\mathrm{red}}
    \right).
    \label{eq:d_dimensional_success_probability}
\end{equation}
With these full transforms and nonzero success probability, every corrected
branch gives the same normalized physical output up to a global phase,
\begin{equation}
    |\psi_{\mathrm{phys}}\rangle
    =
    \frac{1}{
        \sqrt{1-p_{\mathrm{red}}}
    }
    \sum_{\bm{j}\in[N]^d}
    \psi_{\bm{j}}
    |\bm{j}\rangle.
    \label{eq:postselected_physical_state}
\end{equation}

When small controlled phases are omitted, the corrected state
can depend on the Fourier outcome. Section~\ref{subsec:truncation_accuracy}
derives an accuracy guarantee when all outcomes are retained.

\subsection{Energy objective}
\label{subsec:energy_objective}

We now construct an objective whose optimum is the Poisson solution and which
simultaneously penalizes amplitudes in the redundant embedding space.

In the physical-space representation, extend the Poisson operator and source
vector as
\begin{equation}
    A_{\mathrm{ext}}
    =
    A\oplus I_{\mathrm{red}},
    \qquad
    \bm{f}_{\mathrm{ext}}
    =
    \bm{f}\oplus\bm{0},
    \label{eq:extended_physical_operator}
\end{equation}
Here the deterministic output space includes the Fourier ancillas. Its physical
sector is the range of $\Pi_{\rm phys}^{(d)}$ in
Eq.~\eqref{eq:d_dimensional_exact_output}. We identify this sector with the grid
by adjoining the all-zero Fourier ket $|0^d\rangle_a$ to the valid data labels.
In Eq.~\eqref{eq:extended_physical_operator}, $I_{\rm red}$ acts on the
orthogonal complement, and $\bm f_{\rm ext}$ vanishes there. The corresponding
energy functional~\cite{vqa_pde_energy} is
\begin{equation}
    \mathcal{E}_{\mathrm{ext}}(\bm{v})
    =
    \frac{1}{2}
    \bm{v}^{\dagger}
    A_{\mathrm{ext}}
    \bm{v}
    -
    \operatorname{Re}
    \left(
        \bm{f}_{\mathrm{ext}}^{\dagger}
        \bm{v}
    \right).
    \label{eq:extended_energy_functional}
\end{equation}
Its stationary condition gives
\begin{equation}
    A_{\mathrm{ext}}\bm{v}_\star
    =
    \bm{f}_{\mathrm{ext}},
\end{equation}
and hence
\begin{equation}
    \bm{v}_\star
    =
    A_{\mathrm{ext}}^{-1}
    \bm{f}_{\mathrm{ext}}
    =
    \begin{pmatrix}
        A^{-1}\bm{f}\\
        \bm{0}
    \end{pmatrix}
    =
    \begin{pmatrix}
        \bm{u}\\
        \bm{0}
    \end{pmatrix}.
    \label{eq:extended_energy_minimizer}
\end{equation}
To verify that this is the unique global minimum, let
$\bm{e}=\bm{v}-\bm{v}_\star$. Using
$A_{\mathrm{ext}}\bm{v}_\star=\bm{f}_{\mathrm{ext}}$, the linear terms cancel
and
\begin{equation}
    \mathcal{E}_{\mathrm{ext}}(\bm{v})
    -
    \mathcal{E}_{\mathrm{ext}}(\bm{v}_\star)
    =
    \frac{1}{2}
    \bm{e}^{\dagger}
    A_{\mathrm{ext}}
    \bm{e}\geq0.
    \label{eq:energy_global_minimum}
\end{equation}
Since $A_{\mathrm{ext}}$ is positive definite, equality holds only for
$\bm{v}=\bm{v}_\star$.

We use the deterministic QDST to derive the energy objective. Its normalized
output is
$|\psi(\bm{\alpha},\bm{\theta})\rangle$, whereas the solution vector
$\bm{v}_{\star}$ generally has an arbitrary norm. We therefore write
\begin{equation}
    \bm{v}
    =
    c
    |\psi(\bm{\alpha},\bm{\theta})\rangle,
    \qquad
    \langle\psi|\psi\rangle=1,
    \label{eq:scaled_variational_vector}
\end{equation}
where $c\in\mathbb{C}$ determines the overall scale.

Let $|f_{\rm ext}\rangle$ be the normalized source on the data
register, with amplitudes $f_{\bm j}/\|\bm f\|$ at valid grid
labels and zeros elsewhere. We assume this state can be prepared
efficiently. On the joint output register write
$|0^d,f_{\rm ext}\rangle=|0^d\rangle_a\otimes|f_{\rm ext}\rangle$.
Define
\begin{equation}
 \begin{aligned}
 D(\bm\alpha,\bm\theta)&=\langle\psi|A_{\rm ext}|\psi\rangle,\\
 G(\bm\alpha,\bm\theta)&=\|\bm f\|\langle\psi|0^d,f_{\rm ext}\rangle ,
 \end{aligned}
 \label{eq:objective_ab}
\end{equation}
and
\begin{equation}
 S(\bm\alpha,\bm\theta)
 =|\langle\psi|0^d,f_{\rm ext}\rangle|^2
 =\frac{|G|^2}{\|\bm f\|^2}.
\end{equation}
This joint ket is the normalized version of the extended source in
Eq.~\eqref{eq:extended_physical_operator},
\begin{equation}
 |0^d,f_{\rm ext}\rangle
 =\frac{\bm f_{\rm ext}}{\|\bm f\|}
 =\frac{1}{\|\bm f\|}\begin{pmatrix}\bm f\\\bm 0\end{pmatrix}.
 \label{eq:normalized_source_state}
\end{equation}

Substituting Eq.~\eqref{eq:scaled_variational_vector} into
Eq.~\eqref{eq:extended_energy_functional} gives
\begin{equation}
    \mathcal{E}_{\mathrm{ext}}(c)
    =
    \frac{D}{2}|c|^2
    -
    \operatorname{Re}(c^*G).
    \label{eq:scaled_energy}
\end{equation}
Since $D>0$, completing the square gives the optimal scale
\begin{equation}
    c_{\star}
    =
    \frac{G}{D},
    \label{eq:optimal_scale}
\end{equation}
and the corresponding minimum energy
\begin{equation}
    \mathcal{E}_{\min}
    =
    -
    \frac{|G|^2}{2D}=-\frac{\|\bm f\|^2}{2}
    \frac{S}{D}.
    \label{eq:scale_optimized_energy}
\end{equation}

Since $\|\bm f\|^2/2$ is independent of the variational parameters, we minimize
the rescaled energy $J=2\mathcal E_{\min}/\|\bm f\|^2$,
\begin{equation}
 J(\bm\alpha,\bm\theta)
 =-\frac{S(\bm\alpha,\bm\theta)}{D(\bm\alpha,\bm\theta)}
 =-\frac{|\langle\psi|0^d,f_{\rm ext}\rangle|^2}
         {\langle\psi|A_{\rm ext}|\psi\rangle}.
 \label{eq:variational_objective}
\end{equation}
Therefore, minimizing $J$ is equivalent to minimizing the original energy
functional over the variational manifold.

To find the global optimum, apply the Cauchy--Schwarz inequality
to $A_{\rm ext}^{1/2}|\psi\rangle$ and
$A_{\rm ext}^{-1/2}|0^d,f_{\rm ext}\rangle$. This gives
\begin{equation}
 \begin{aligned}
 &|\langle\psi|0^d,f_{\rm ext}\rangle|^2\\
 &\quad\le \langle\psi|A_{\rm ext}|\psi\rangle
 \langle0^d,f_{\rm ext}|A_{\rm ext}^{-1}|0^d,f_{\rm ext}\rangle .
 \end{aligned}
 \label{eq:objective_cauchy_schwarz}
\end{equation}

Hence
\begin{equation}
    J
    \geq
    -
    \langle
    0^d,f_{\mathrm{ext}}
    |
        A_{\mathrm{ext}}^{-1}
    |
    0^d,f_{\mathrm{ext}}
    \rangle,
    \label{eq:objective_lower_bound}
\end{equation}
with equality if and only if
\begin{equation}
    |\psi\rangle
    \propto
    A_{\mathrm{ext}}^{-1}
    |0^d,f_{\mathrm{ext}}\rangle
    \propto
    \begin{pmatrix}
        \bm{u}\\
        \bm{0}
    \end{pmatrix}.
    \label{eq:objective_optimal_direction}
\end{equation}
This is the minimum over all normalized states. The variational family attains
it if it contains the solution direction. At that direction $|c_\star|=\|\bm
u\|$. For any other direction Eq.~\eqref{eq:optimal_scale} gives its
energy-minimizing scale.

The redundant penalty can also be seen explicitly. Decompose the normalized
physical-space state as
\begin{equation}
    |\psi\rangle
    =
    \sqrt{1-p_{\mathrm{red}}}
    \bigl(|0^d\rangle_a\otimes|\psi_{\mathrm{phys}}\rangle\bigr)
    +
    \sqrt{p_{\mathrm{red}}}
    |\psi_{\mathrm{red}}\rangle,
    \label{eq:physical_redundant_decomposition}
\end{equation}
where
both components of nonzero weight are normalized. We remove the global phase
$i^d$ in Eq.~\eqref{eq:d_dimensional_exact_output}. The data state $|\psi_{\rm
phys}\rangle$ then agrees with Eq.~\eqref{eq:postselected_physical_state}
whenever $p_{\rm red}<1$. The joint state $|\psi_{\rm red}\rangle$ is orthogonal
to the physical sector.

For $p_{\rm red}<1$, we define the following quantities on the physical grid.
\begin{equation}
    D_{\mathrm{phys}}
    =
    \langle
        \psi_{\mathrm{phys}}
    |
        A
    |
        \psi_{\mathrm{phys}}
    \rangle,
    \quad
    S_{\mathrm{phys}}
    =
    |\langle
        \psi_{\mathrm{phys}}
    |
        f_{\mathrm{ext}}
    \rangle|^2.
\end{equation}
Using the orthogonality in Eq.~\eqref{eq:physical_redundant_decomposition} and
$A_{\rm ext}=A\oplus I_{\rm red}$, we obtain
\begin{equation}
    J(p_{\mathrm{red}})
    =
    -
    \frac{
        (1-p_{\mathrm{red}})
        S_{\mathrm{phys}}
    }{
        (1-p_{\mathrm{red}})
        D_{\mathrm{phys}}
        +
        p_{\mathrm{red}}
    }.
    \label{eq:objective_redundant_weight}
\end{equation}
At fixed normalized physical direction, $D_{\mathrm{phys}}$ and
$S_{\mathrm{phys}}$ are constant. For $S_{\mathrm{phys}}>0$, differentiating
gives
\begin{equation}
    \frac{dJ}{dp_{\mathrm{red}}}
    =
    \frac{
        S_{\mathrm{phys}}
    }{
        \left[
            (1-p_{\mathrm{red}})
            D_{\mathrm{phys}}
            +
            p_{\mathrm{red}}
        \right]^2
    }
    >
    0.
    \label{eq:redundant_weight_derivative}
\end{equation}
Thus $J$ increases strictly with $p_{\rm red}$ along this direction. If $S_{\rm
phys}=0$, both $J$ and the derivative vanish. At $p_{\rm red}=1$, the source
overlap vanishes and Eq.~\eqref{eq:variational_objective} gives $J=0$ directly.

For later use, let $w=1-p_{\rm red}$. For $w>0$ the deterministic numerator is
$S=wS_{\rm phys}$. The full-QFT postselected circuit returns the normalized
physical state on success. Its conditional squared source overlap is therefore
$S_{\rm phys}$. Section~\ref{subsec:truncated_objective} explains how the
measured success probability restores the weight $w$ and how to evaluate the
objective when Fourier gates are omitted.

Both circuits evaluate the denominator on the spectral input
$|\widetilde\psi\rangle$. The deterministic QDST implements the
sine transform on valid modes and preserves the complementary
weight. Thus the spectral operator $\widetilde A_{\rm ext}$ is
diagonal. In particular,
\begin{equation}
    \langle
        \psi
    |
        A_{\mathrm{ext}}
    |
        \psi
    \rangle
    =
    \langle
        \widetilde{\psi}
    |
        \widetilde{A}_{\mathrm{ext}}
    |
        \widetilde{\psi}
    \rangle,
    \label{eq:energy_expectation_equivalence}
\end{equation}
where
\begin{equation}
    \widetilde{A}_{\mathrm{ext}}
    =
    \sum_{\bm{k}\in[N]^d}
    \lambda_{\bm{k}}
    |\bm{k}\rangle\langle\bm{k}|
    +
    \sum_{\bm{k}\in[N+1]^d\setminus[N]^d}
    |\bm{k}\rangle\langle\bm{k}|.
    \label{eq:extended_spectral_operator}
\end{equation}
We therefore estimate $D$ by averaging these known diagonal
entries over computational-basis measurements of $|\widetilde\psi\rangle$.
This requires a single measurement basis and avoids an operator
decomposition.

\section{Truncation accuracy and resource requirements}
\label{sec:resource_analysis}

Omitting small controlled phases shortens the postselected
QDST. We choose a cutoff that controls the error after
postselection, derive the resulting change in the training
objective, and count the required gates and measurements.

\subsection{Fourier cutoff and accuracy of the returned state}
\label{subsec:truncation_accuracy}

Each Fourier transform acts on $n=\log_2(N+1)$ data qubits and
one Fourier ancilla. Let $t$ denote the largest qubit separation
retained in the controlled phases, with $1\le t\le n$. We keep
the angles $\pi/2^s$ for $1\le s\le t$ and use the adjoint of
this circuit for the inverse transform. Thus $t=2$ retains the
$\pi/2$ and $\pi/4$ phases. In this section the subscript $\mathrm{full}$
means that the postselected circuit uses $t=n$.

Fix the normalized spectral input
$|y\rangle=|\widetilde\psi(\bm\alpha,\bm\theta)\rangle$ of
Eq.~\eqref{eq:frequency_variational_state}, with weight
$w=1-p_{\rm red}$ on valid modes. Denote the strings of LCU and
Fourier outcomes by $b$ and $a$, respectively. A run succeeds
when all flags are one, with probability $p_t=\Pr(b=1^d)$.
In particular, $p_{\rm full}=2^{-d}w$ by
Eq.~\eqref{eq:d_dimensional_success_probability}.
On success we apply the corrections in
Eq.~\eqref{eq:fourier_ancilla_corrections} and keep every Fourier
outcome. Let $|\psi_{a,t}\rangle$ be the normalized corrected
data state for outcome $a$. Discarding the record of $a$ gives
\[
 \rho_t=\sum_a\Pr(a\mid b=1^d)
           |\psi_{a,t}\rangle\langle\psi_{a,t}|
 \qquad(p_t>0),
\]
where the sum includes only outcomes of positive conditional
probability. The weights sum to one. Each corrected branch has
support on the physical grid for every cutoff
(Appendix~\ref{app:one_lcu}). With the full QFT the branches
agree up to a phase, giving
$\rho_{\rm full}=|\psi_{\rm phys}\rangle\langle\psi_{\rm phys}|$
by Eq.~\eqref{eq:postselected_physical_state}. Truncation can
make the branches different, so $\rho_t$ can be mixed.

For a prescribed trace-distance tolerance $0<\epsilon<1$,
a sufficient cutoff is
\begin{equation}
 t_\epsilon=\min\!\left\{n,\,
 \left\lceil\log_2\!\frac{4\sqrt{2}\,\pi d(n+1)}{\epsilon}
 \right\rceil\right\}.
 \label{eq:qdst_cutoff_accuracy}
\end{equation}
For any $w>0$ and $t\ge t_\epsilon$, we have
$p_t>0$ and
\begin{equation}
 \tfrac12\|\rho_t-\rho_{\rm full}\|_1\le\epsilon ,
 \label{eq:conditional_qdst_bound}
\end{equation}
where $\|X\|_1=\operatorname{Tr}\sqrt{X^\dagger X}$ is the trace
norm. At fixed input, truncation changes the
probability of any specified measurement outcome on the data
by at most $\epsilon$. The cutoff is independent of $w$. Both
circuits annihilate all input modes outside the valid subspace,
so the common factor $\sqrt w$ cancels upon normalization.
Appendix~\ref{app:tensor_cutoff} derives the cutoff and
Appendix~\ref{app:normalized_output} proves the trace-distance bound.

\subsection{Evaluating the Poisson objective after postselection}
\label{subsec:truncated_objective}

Write $J(y)=-S/D(y)$ for the exact objective in
Eq.~\eqref{eq:variational_objective} at input $|y\rangle$. We measure
$D(y)=\langle y|\widetilde A_{\rm ext}|y\rangle$ before the
QDST. By Eq.~\eqref{eq:energy_expectation_equivalence}, this expectation
is the denominator of $J$ at every cutoff.

For the numerator, a source test on the corrected data projects
onto $|f_{\rm ext}\rangle$. Its conditional probability of
success is $\langle f_{\rm ext}|\rho_t|f_{\rm ext}\rangle$.
With the full QFT and $w>0$ this probability equals $S_{\rm phys}$,
whereas the numerator in Eq.~\eqref{eq:variational_objective}
is $S=wS_{\rm phys}$. We recover the factor $w$ by recording
LCU success as well, since $p_{\rm full}=2^{-d}w$.

Accordingly, we count runs in which both tests succeed. On the
joint state after correction, before conditioning on the flags,
the projector for this event is
\[
 \mathcal M_f=|1^d\rangle\langle1^d|_b\otimes I_a
                     \otimes |f_{\rm ext}\rangle\langle f_{\rm ext}|,
\]
where $I_a$ is the identity on the Fourier ancillas. Denote the
probability of this event by $\langle\mathcal M_f\rangle_t$.
The objective used for training is
\begin{equation}
 \begin{aligned}
 J_t(y)&=-\frac{2^d\langle\mathcal M_f\rangle_t}{D(y)}\\
 &=-\frac{2^d p_t\,\langle f_{\rm ext}|\rho_t|f_{\rm ext}\rangle}
               {D(y)}\qquad(p_t>0).
 \end{aligned}
 \label{eq:truncated_objective}
\end{equation}
If $p_t=0$, the conditional state is undefined, but the first line still gives
$J_t=0$. Using the joint frequency requires no separate
estimate of $p_{\rm red}$. With the full QFT, $J_{\rm full}=J$
for every input.

Equation~\eqref{eq:conditional_qdst_bound} controls the conditional
source overlap. To bound $J_t$, we must also account for the change
in $p_t$. Bounding the joint probability directly
(Appendix~\ref{app:objective_error}) gives, for $t\ge t_\epsilon$,
\begin{equation}
 |J_t(y)-J(y)|\le\epsilon+\epsilon^2/4
 \equiv\delta .
 \label{eq:truncated_objective_bound}
\end{equation}
This bound holds uniformly over the variational family. Let $\xi\ge0$ be an
optimization tolerance. If training brings
$J_t$ within $\xi$ of its infimum over that family,
the same parameters give a value of $J$ within $\xi+2\delta$
of its own infimum. The optimization paths can differ.
Appendix~\ref{app:objective_error} also shows that for a
fixed problem, if the ansatz can represent the exact solution
direction, the fidelity of the trained output tends to one as
$\xi$ and $\epsilon$ tend to zero.

\subsection{Qubits and gates}
\label{subsec:gate_complexity}

Table~\ref{tab:qdst_resources} counts logical one- and two-qubit
gates for one execution of the QDST, assuming arbitrary rotation
angles and unrestricted connectivity. Both implementations also
prepare the spectral input. With a bounded number of gates per
active qubit per layer, this preparation costs
$O[d(m_1 n_K+m_2 n)]$ gates.

In each coordinate the deterministic circuit uses a full QFT
and the basis changes $T,T^\dagger$. To implement $T$ in
Eq.~\eqref{eq:basis_transformation_T}, apply a Hadamard to $a$
when the data label is nonzero. Then, if $a=1$, negate the data
label modulo $N+1$. This leaves the two unpaired states unchanged.
With $O(n)$ clean work qubits, the nonzero test, modular negation,
and cyclic shifts each cost $O(n)$ gates, including
uncomputation~\cite{938674,Nielsen_Chuang_2010}.

The postselected circuit replaces the basis changes by an LCU
flag and the corrections in Eq.~\eqref{eq:fourier_ancilla_corrections}.
Each forward or inverse Fourier block retains
$\sum_{s=1}^t(n+1-s)=t(n+1)-t(t+1)/2$ controlled phases.
Adding the LCU control costs a constant number of elementary
gates per gate in either block. The remaining operations cost
$O(n)$ gates per coordinate. Including workspace, both
implementations use $O(dn)$ qubits.

\begin{table}[!htb]
\centering

\caption{QDST resources per attempt. Register counts include
the data, Fourier ancillas, and any LCU flags. Temporary work
qubits are counted separately in the text.}
\label{tab:qdst_resources}
\setlength{\tabcolsep}{3pt}
\begin{tabular}{@{}lcc@{}}
\toprule
Implementation & Register qubits & QDST gates \\
\midrule
Deterministic, full & $d(n+1)$ & $O(dn^2)$ \\
Postselected, full & $d(n+2)$ & $O(dn^2)$ \\
Postselected, cutoff $t$ & $d(n+2)$ & $O(dnt)$ \\
Postselected, $t=t_\epsilon$ & $d(n+2)$
 & $O\!\big(dn\log(dn/\epsilon)\big)$ \\
\bottomrule
\end{tabular}
\end{table}

Since $t_\epsilon\le n$, the last row is also bounded by
$O(dn^2)$. At fixed $d$ and $\epsilon$, truncation reduces the
gate count per attempt from $O(n^2)$ to $O(n\log n)$ as the
grid is refined. The cost per successful output also depends
on $p_t$. For $t\ge t_\epsilon$, Appendix~\ref{app:normalized_output}
gives
\begin{equation}
 (1-\epsilon/2)^2p_{\rm full}\le p_t
                  \le(1+\epsilon/2)^2p_{\rm full}.
 \label{eq:relative_success_probability}
\end{equation}
Thus one success takes $1/p_t=\Theta(2^d/w)$ attempts on
average for $w>0$. At modest $d$ and with $w$ bounded away
from zero, the repetition cost stays bounded as the grid is
refined. The shorter postselected circuit is then attractive
when gates per run are limited. At large $d$, the deterministic
circuit avoids the exponential repetition cost and returns the
embedded state in one execution.

\subsection{Measurements per objective evaluation}
\label{subsec:measurement_cost}

Fix $|y\rangle$ and a statistical tolerance
$0<\epsilon_{\rm stat}<1$. For the deterministic circuit, we
require $|\widehat J-J|\le\epsilon_{\rm stat}$ at fixed confidence.
Here $\widehat J=-\widehat S/\widehat D$. We estimate $S$ by
the frequency of projection onto the joint source state
$|0^d\rangle_a\otimes|f_{\rm ext}\rangle$. On separate preparations
we measure the spectral input in the computational basis. Let
$L$ be the diagonal entry of $\widetilde A_{\rm ext}$ for the
observed label. Its mean is $D$ and its sample mean is $\widehat D$.
Every sample satisfies $L\ge1$ by Eqs.~\eqref{eq:eigenvalue_bounds}
and~\eqref{eq:extended_spectral_operator}. Since $\widehat D\ge1$
and $0\le S\le1$,
\[
 |\widehat J-J|\le|\widehat S-S|+\frac{|\widehat D-D|}{D}.
\]
It suffices to bound each term by $\epsilon_{\rm stat}/4$.
This choice also accommodates the scaled numerator after
postselection.

For independent preparations, Chebyshev's inequality gives
sufficient sample counts $M_S=O(\epsilon_{\rm stat}^{-2})$
for the numerator and
$M_D=O(1+\operatorname{Var}(L)/(D^2\epsilon_{\rm stat}^2))$
for the denominator. One spectral measurement suffices when
$\operatorname{Var}(L)=0$. The total is
\begin{equation}
 M_S+M_D=O\!\left[\frac{1}{\epsilon_{\rm stat}^2}
             \left(1+\frac{\operatorname{Var}(L)}{D^2}\right)\right].
 \label{eq:objective_measurement_cost}
\end{equation}

For the postselected circuit, $M_D$ is unchanged and $M_S$
counts LCU successes. We repeat the circuit until we have $M_S$
successes and divide the number that pass the source test by
the total number of attempts. Replacing the joint probability
and $D$ in Eq.~\eqref{eq:truncated_objective} by this frequency
and $\widehat D$ defines the estimate $\widehat J_t$. For $w>0$ and $t\ge
t_\epsilon$, the same
orders of $M_S$ and $M_D$ suffice to achieve
$|\widehat J_t-J_t|\le\epsilon_{\rm stat}$
(Appendix~\ref{app:sampling}). The expected number of circuit
preparations is now $M_D+M_S/p_t$. Including the truncation
error in Eq.~\eqref{eq:truncated_objective_bound}, we obtain
\[
 |\widehat J_t-J|\le\epsilon_{\rm stat}+\epsilon+\epsilon^2/4
\]
at the same confidence. These counts refer to a single
objective evaluation at fixed parameters.

\section{Numerical results}
\label{sec:numerical_results}

We solve the same finite-difference problem classically to obtain
the reference vector $\bm u_{\rm ref}=A^{-1}\bm f$. Let
$|u_{\rm ref}\rangle$ denote its normalized state
[Eq.~\eqref{eq:physical_solution_state}]. In
Figs.~\ref{fig:gaussian_convergence}--\ref{fig:mode_ablation}
and Fig.~\ref{fig:noise_robustness}, the spectral circuit uses
the exact deterministic QDST. Let $|u_{\rm VQA}\rangle$ be the
variational output restricted to the physical grid and normalized
there, assuming nonzero physical weight. We report the fidelity
\begin{equation}
 F_u=|\langle u_{\rm ref}|u_{\rm VQA}\rangle|^2 ,
 \label{eq:numerical_solution_fidelity}
\end{equation}
For the postselected QDST in Fig.~\ref{fig:qdst_truncation}, the
returned state can be mixed. Section~\ref{subsec:qdst_truncation_numerics}
gives the corresponding fidelity.

\subsection{Convergence and spectral structure}

\label{subsec:numerical_convergence}

\begin{figure*}[!tp]
\centering
\includegraphics[width=.9\textwidth]{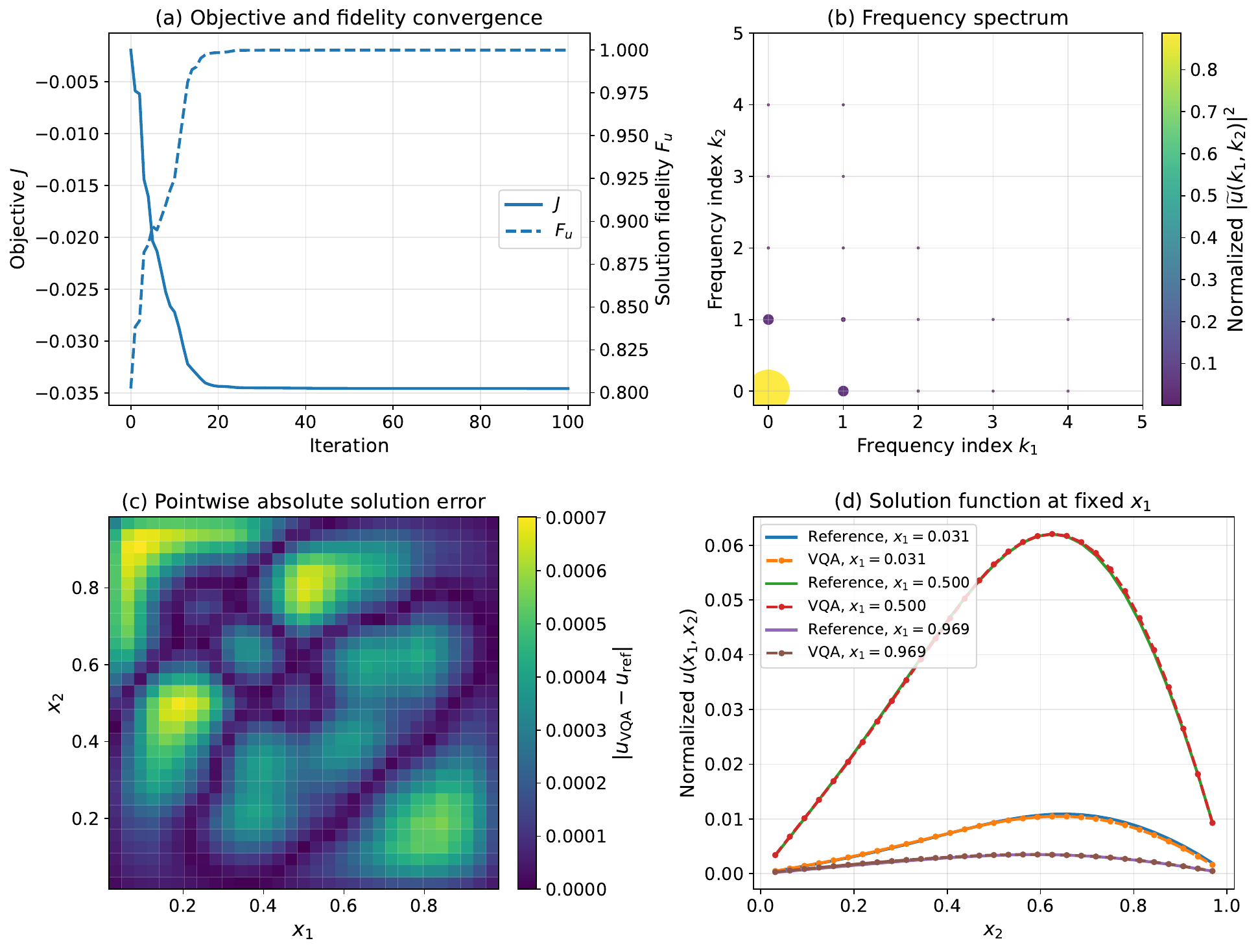}
\caption{Off-center Gaussian source on a $31\times31$ grid.
(a) Median objective $J$ (solid line) and median solution fidelity
$F_u$ (dashed line) over five initializations. Iteration zero precedes
the first optimizer update. (b) Sine-mode probabilities
of the normalized classical reference solution, with zero-based indices
$k_1,k_2$. (c) Absolute differences between the normalized variational
and reference amplitudes after sign alignment. (d) Classical solution
profiles (solid lines) and variational profiles (dashed lines with
circular markers) along
$x_2$ at $x_1=1/32$, $1/2$, and $31/32$. Panels (c) and (d) use the
final state from the first of the five initializations (seed 2010).}
\label{fig:gaussian_convergence}
\end{figure*}

We first consider an off-center Gaussian source on the unit square,
\begin{equation}
 f(x_1,x_2)=\exp\!\left[-10\bigl((x_1-0.3)^2+(x_2-0.7)^2\bigr)\right].
 \label{eq:numerical_gaussian_source}
\end{equation}
We use $N=31$ interior points per direction and a spectral circuit
with $K_0=4$, $m_1=3$, and $m_2=1$. Starting from the same five
random initializations as in Fig.~\ref{fig:ansatz_comparison}(a),
we minimize $J$ in Eq.~\eqref{eq:variational_objective} using
L-BFGS-B. We evaluate the exact QDST with the orthonormal type-I
discrete sine transform.

Figure~\ref{fig:gaussian_convergence}(a) shows how the solution
fidelity changes as the objective decreases. From initialization to
iteration 100, the median $J$ decreases from $-0.001941$ to
$-0.034574$, close to the discrete minimum $-0.034604$. The median
$F_u$ rises from $0.80248$ to $0.99992$ and first reaches $0.99$ at
iteration 15.

Panel (b) shows the low-frequency concentration of the classical
discrete solution. The lowest mode $(k_1,k_2)=(0,0)$ carries
$88.72\%$ of its squared norm, and the first four modes in each
direction together carry $99.991\%$. This concentration is consistent
with the high-frequency suppression in
Eq.~\eqref{eq:inverse_eigenvalue_bounds}. On the physical grid, the
largest pointwise difference between the normalized variational and
classical solution amplitudes is $7.01\times10^{-4}$ [panel (c)].
The variational solution closely follows the classical discrete
solution along all three cuts shown in panel (d).

\subsection{Comparison with physical-space ansatzes}
\label{subsec:numerical_ansatz_comparison}

\begin{figure*}[!tp]
\centering
\includegraphics[width=.9\textwidth]{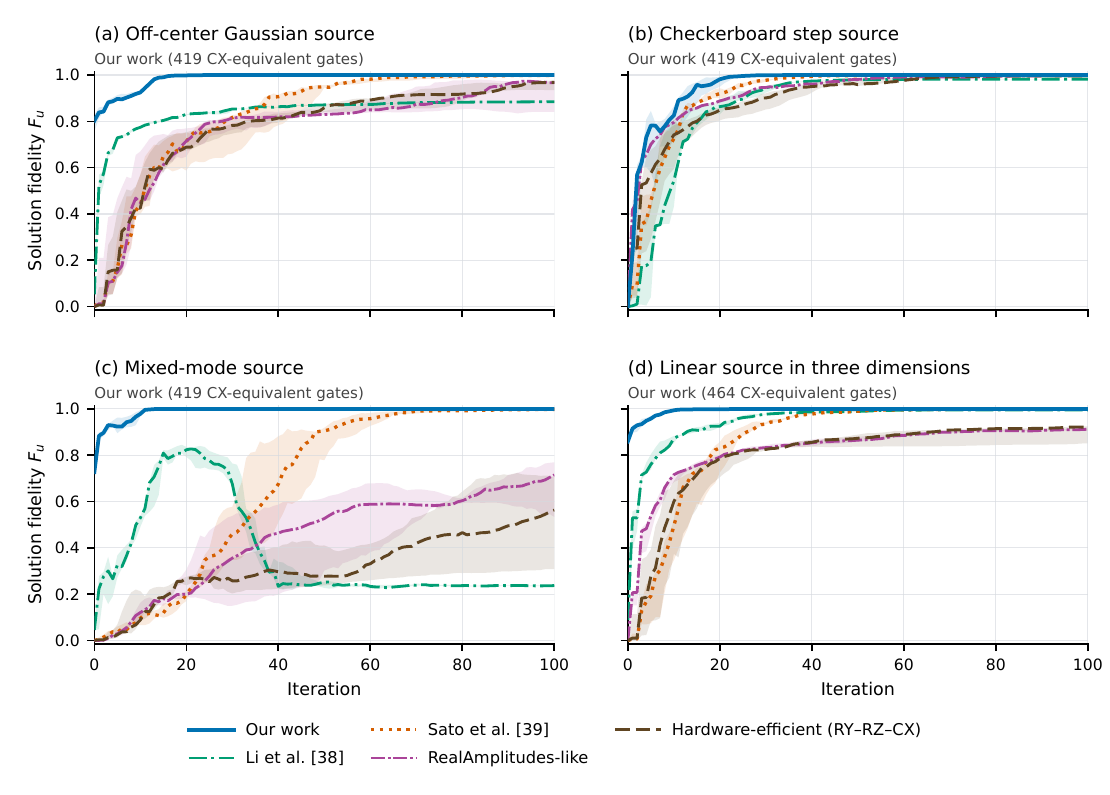}
\caption{Solution fidelity at comparable two-qubit gate counts
for (a) the off-center Gaussian, (b) the discontinuous checkerboard,
(c) the source constructed from the two-mode solution, and (d) the
three-dimensional linear source. The indicated gate count for the
spectral circuit includes the deterministic QDST. Lines show medians
and bands show interquartile ranges over five initializations.}
\label{fig:ansatz_comparison}
\end{figure*}

\begin{figure*}[!tp]
\centering
\includegraphics[width=.9\textwidth]{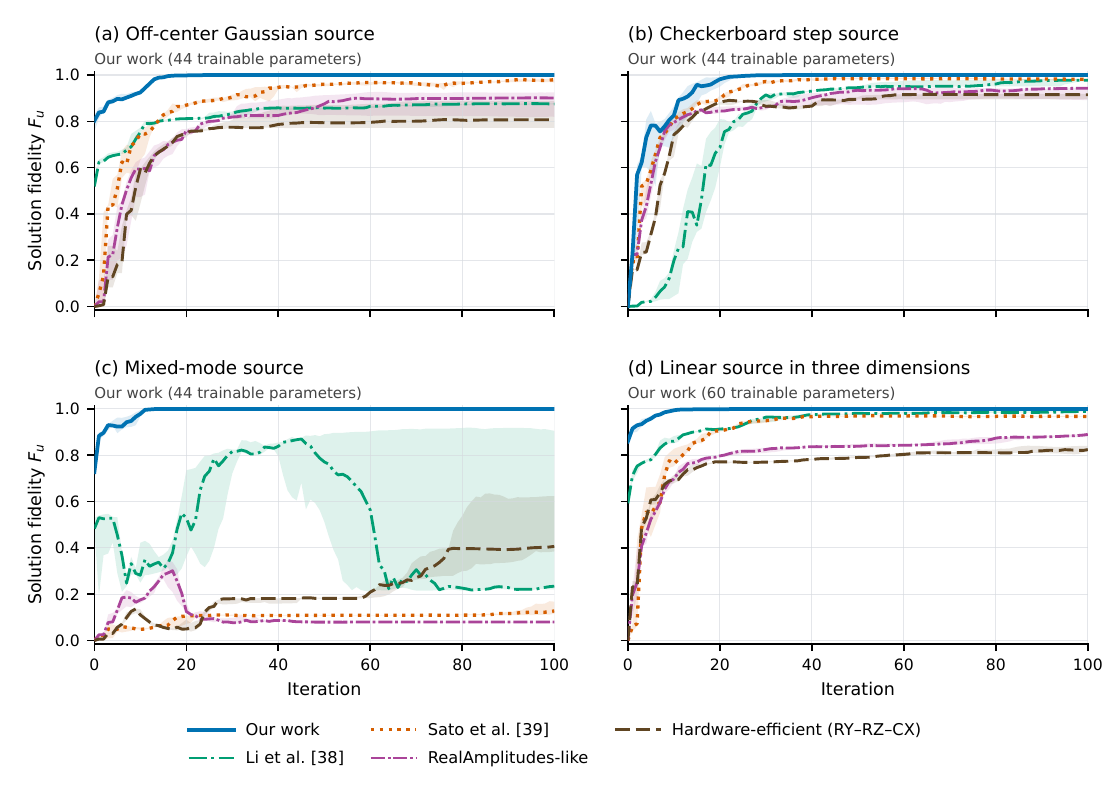}
\caption{Solution fidelity at comparable trainable parameter counts
for the same sources and ansatzes as in Fig.~\ref{fig:ansatz_comparison}.
The spectral circuit has 44 parameters in two dimensions and 60 in
three dimensions. Lines and bands give the median and interquartile
range over five initializations.}
\label{fig:parameter_comparison}
\end{figure*}

Figures~\ref{fig:ansatz_comparison} and~\ref{fig:parameter_comparison}
compare spectral and physical-space ansatzes on four Poisson
problems. Panels (a)--(c) use a $31\times31$ grid. Panel (a)
uses the off-center Gaussian of Eq.~\eqref{eq:numerical_gaussian_source}.
Panel (b) uses the discontinuous checkerboard source
$f(x_1,x_2)=\operatorname{sgn}(1/2-x_1)\operatorname{sgn}(1/2-x_2)$,
where $\operatorname{sgn}(0)=0$. This is a two-dimensional extension
of the sign-changing step used by Sato \emph{et al.}~\cite{vqa_pde_energy}.

For panel (c), we prescribe a discrete reference solution
$\bm u_{\rm ref}$ with only two nonzero sine coefficients. In the
zero-based indexing of Fig.~\ref{fig:gaussian_convergence}(b), the
$(0,0)$ and $(8,0)$ modes have positive coefficients with squared
amplitudes in the ratio $8:2$. Applying the discrete Poisson operator
then gives the corresponding source $\bm f=A\bm u_{\rm ref}$.
Panel (d) uses
$f(x_1,x_2,x_3)=(x_1+x_2+x_3)/3$ on a $15^3$ grid, extending the
one-dimensional test $f(x)=x$ of Liu \emph{et
al.}~\cite{vqa_pde_PhysRevA.104.022418}
to the unit cube.

The spectral ansatz uses $R_y$ rotations and CNOT gates with
$K_0=4$, $m_1=3$, and $m_2=1$. We compare it with four circuits
that prepare the variational state on the physical grid. The
alternating ansatz of Li \emph{et al.}~\cite{vqa_pde_PhysRevA.108.032418}
assigns independent angles to the individual driver and mixer terms.
Sharing one angle among the driver terms and another among the mixer
terms in each layer recovers the parametrization of Liu
\emph{et al.}~\cite{vqa_pde_PhysRevA.104.022418}. We therefore use
the Li ansatz to represent this family and implement its driver with
one first-order product-formula step per layer. The other three
circuits are the $R_y$ ansatz with alternating
even and odd controlled-$Z$ links of Sato \emph{et al.}~\cite{vqa_pde_energy},
a RealAmplitudes-like $R_y$--CNOT circuit, and a hardware-efficient
$R_y$--$R_z$--CNOT circuit.

For all five ansatzes, we minimize $J$ in Eq.~\eqref{eq:variational_objective}
using L-BFGS-B with analytic statevector gradients. Each circuit is trained for
up to 100 iterations
from five random initializations, with angles drawn from a zero-mean
normal distribution of standard deviation $0.1$ radians. In
Fig.~\ref{fig:ansatz_comparison}, we count CNOT-equivalent gates per
state preparation. Adding the deterministic QDST to the spectral
ansatz gives $G_2=25+394=419$ in two dimensions and $G_2=38+426=464$
in three dimensions. These counts include the explicit logical CX decomposition
of the basis changes, shifts, QFT phases, and bit-reversal swaps. They describe
one state preparation for the numerator. The spectral denominator requires only
the variational gates.
For each physical-space ansatz, we use the smallest layer count that
reaches or exceeds the corresponding gate count. In
Fig.~\ref{fig:parameter_comparison}, we choose the layer count that
comes closest to the spectral ansatz in number of trainable parameters,
taking the larger count in a tie. Over all five initializations and four
problems, the final spectral states have valid-grid weight $w>0.9995$, so their
high conditional fidelities are accompanied by high probability of occupying the
physical grid.

At comparable two-qubit gate counts, the median $F_u$ for the spectral ansatz
first reaches $0.99$ at iterations 15, 22, 11, and 10 in panels (a)--(d),
respectively. The earliest crossings among the physical-space ansatzes occur at
iterations 68, 37, 70, and 50 in the same order. At comparable parameter counts,
the final median spectral fidelity exceeds $0.999$ on all four problems. The
highest final medians among the physical-space circuits are $0.9795$, $0.9815$,
$0.4062$, and $0.9895$, respectively. The largest separation occurs for the
two-mode source, for which the spectral circuit recovers the high-frequency
component and reaches $F_u>0.99999$.

The benchmarks cover linear forcing in three dimensions, smooth nonlinear and
discontinuous source profiles, and a two-mode problem whose solution retains a
substantial high-frequency component. Across all four problems, the spectral
ansatz reaches high solution fidelity in fewer optimization iterations than the
physical-space ansatzes tested at comparable two-qubit gate counts. At
comparable parameter counts, it also achieves higher final fidelity in every
case.

\subsection{Role of the low-frequency window and the correction circuit}
\label{subsec:mode_ablation}

\begin{figure}[!htbp]
\centering
\includegraphics[width=0.9\columnwidth]{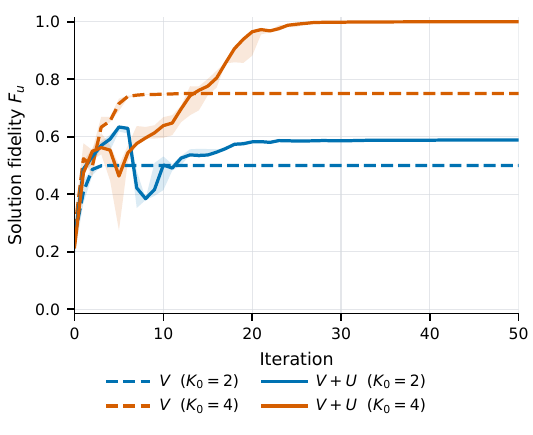}
\caption{Fidelity on the eight-mode problem for $K_0=2$ and 4.
Dashed curves use $V$ alone and solid curves include the full-register
correction $U$. Lines and bands give the median and interquartile
range over five initializations.}
\label{fig:mode_ablation}
\end{figure}

\begin{figure*}[!tp]
\centering
\includegraphics[width=.9\textwidth]{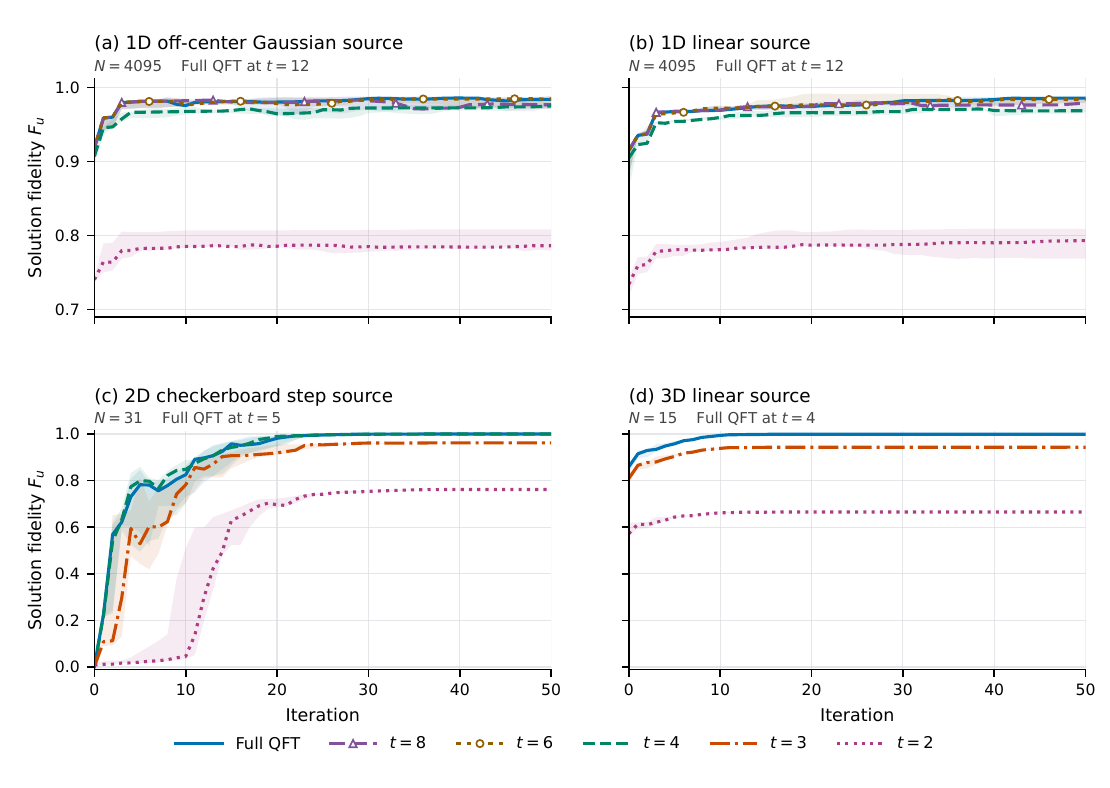}
\caption{Conditional solution fidelity $F_u$ versus optimization
iteration for different QFT cutoffs. Panels (a) and (b) use the
Gaussian source $f(x)=\exp[-10(x-0.3)^2]$ and linear source $f(x)=x$,
respectively,
on a grid with $N=4095$ interior points. Panels (c) and (d) use the
$31\times31$ checkerboard and $15^3$ linear problems of
Fig.~\ref{fig:ansatz_comparison}. The full QFT corresponds to $t=12$
in (a) and (b), $t=5$ in (c), and $t=4$ in (d). Lines show medians
and shaded bands show interquartile ranges over five initializations.}
\label{fig:qdst_truncation}
\end{figure*}

For the Gaussian source, $\Omega_4$ contains nearly all of the
solution weight [Fig.~\ref{fig:gaussian_convergence}(b)]. To test the
role of $U$ when higher spatial frequencies contribute appreciably, we
prescribe a normalized discrete solution $\bm u_{\rm ref}$ with eight
positive sine coefficients on a $31\times31$ grid and set
$\bm f=A\bm u_{\rm ref}$. With the zero-based mode indices of
Eq.~\eqref{eq:one_dimensional_sine_mode}, the initial window is
$\Omega_{K_0}=\{0,\ldots,K_0-1\}^2$. The modes $(0,0)$
and $(1,0)$ lie in $\Omega_2$ and each carry $1/4$ of the squared
norm of the reference solution. The larger window $\Omega_4$ contains
four additional occupied modes, $(2,0)$, $(3,0)$, $(2,2)$,
and $(3,2)$, each with weight $1/16$. The two remaining modes,
$(2,6)$ and $(3,6)$, lie outside $\Omega_4$ and each carry $1/8$.

Figure~\ref{fig:mode_ablation} compares $V$ alone with $UV$ at
$K_0=2$ and 4. Here we use $R_y$ rotations with trainable
controlled-$R_y$ gates on the entangling links, $m_1=3$, and $m_2=1$
when $U$ is present. The $K_0=4$ circuit with $U$ can represent this
particular solution exactly by construction. We train all four
variants from five random initializations independent of that
construction. For the 50-step runs in this figure and
Fig.~\ref{fig:qdst_truncation}, if L-BFGS-B converges early we complete
the remaining updates by gradient descent with backtracking on the
objective of that run.

With $V$ alone, the spectral state is supported on
$\Omega_{K_0}$. By the Cauchy--Schwarz inequality, its fidelity
cannot exceed the total solution weight in that window,
\[
 F_u\le \sum_{\bm k\in\Omega_{K_0}}
            |\widetilde u_{{\rm ref},\bm k}|^2 ,
\]
where $\widetilde u_{{\rm ref},\bm k}$ are the normalized sine
coefficients. The median fidelities reach these bounds to
the precision shown, $0.50$ for $K_0=2$ and $0.75$ for $K_0=4$.
Adding $U$ raises the
median fidelity at iteration 50 to $0.58834$ and $0.999975$,
respectively. Widening the window gives $V$ access to indices 2 and 3
in each direction. The full-register correction also recovers weight
at $k_2=6$, beyond that window. For smooth or slowly varying sources, the
inverse Poisson operator
can concentrate most of the solution weight in a small set of low
modes, as in Fig.~\ref{fig:gaussian_convergence}(b). In this regime
$V$ targets the dominant modes using only a few qubits per direction.
When higher frequencies retain appreciable weight, $U$ gives the
ansatz access to these modes without enlarging the initial window.

\subsection{Effect of QFT truncation}
\label{subsec:qdst_truncation_numerics}

Truncating the QFT removes long-range controlled-phase gates from
the postselected QDST. To examine how this affects solution fidelity,
we solve the Poisson equation with an off-center Gaussian and a linear
source in one dimension, a discontinuous checkerboard source in two
dimensions, and a linear source in three dimensions. For each of the
four problems in Fig.~\ref{fig:qdst_truncation}, we fix $K_0=4$,
$m_1=3$, and $m_2=1$. We optimize the ansatz independently at each cutoff,
including the full-QFT reference, using the same five initializations
and 50 iterations per run.

For each truncated circuit we include all corrected Fourier outcomes.
The simulation sums their squared source overlaps weighted by the
joint probabilities of the corresponding outcomes and LCU success.
This sum gives $p_t\langle f_{\rm ext}|\rho_t|f_{\rm ext}\rangle$
in Eq.~\eqref{eq:truncated_objective}. For the full QFT the same
objective reduces to $J$. At every cutoff we evaluate $D(y)$ on the
spectral input.

On the data register, we pad the reference state with zeros
outside the physical grid. Thus
\[
 |u_{\rm ref}\rangle=\frac{1}{\|\bm u_{\rm ref}\|}
 \sum_{\bm j\in[N]^d}u_{{\rm ref},\bm j}|\bm j\rangle .
\]
Adjoining $|0^d\rangle_a$ gives the solution direction in
Eq.~\eqref{eq:objective_optimal_direction}.
For each cutoff $t$, including the full QFT, the fidelity
$F_u$ plotted in Fig.~\ref{fig:qdst_truncation} is given by
\begin{equation}
 F_u^{(t)}=\langle u_{\rm ref}|\rho_t|u_{\rm ref}\rangle
 \qquad (p_t>0).
 \label{eq:numerical_truncated_objective}
\end{equation}
For every cutoff, the corrected state has support only on the
physical grid (Appendix~\ref{app:one_lcu}). No further projection
is applied. With the full QFT, $F_u^{(\rm full)}$ reduces to
Eq.~\eqref{eq:numerical_solution_fidelity}.

The fidelity in Eq.~\eqref{eq:numerical_truncated_objective} is
the probability of projecting onto $|u_{\rm ref}\rangle$. For
the same input with $w>0$, Eq.~\eqref{eq:conditional_qdst_bound}
therefore gives [see Eq.~\eqref{eq:fidelity_change}]
\[
 \big|F_u^{(t)}-F_u^{(\rm full)}\big|\le\epsilon
 \qquad (t=t_\epsilon).
\]
In particular, if the full QFT returns the exact solution direction,
then $F_u^{(t)}\ge 1-\epsilon$.

Equation~\eqref{eq:qdst_cutoff_accuracy} gives a sufficient cutoff
uniformly over the input states with $w>0$. Smaller cutoffs can
suffice for particular sources. For example, at $\epsilon=0.1$
the bound gives $t_\epsilon=12$ for Figs.~\ref{fig:qdst_truncation}(a)
and \ref{fig:qdst_truncation}(b), corresponding to the full QFT.
Using $t=6$ reduces the number
of controlled phases per Fourier block from 78 to 57. The final
median fidelities are $0.9848$ and $0.9840$, respectively, close
to the full-QFT values of $0.9841$ and $0.9858$. At $t=2$ the
fidelities fall appreciably below the full-QFT results in all four
panels.

To isolate the effect of truncation, we also hold the parameters
trained at $t=6$ fixed and apply both transforms to each of these
inputs. The median of $|F_u^{(6)}-F_u^{(\rm full)}|$ over the five
initializations is $7.4\times10^{-4}$ in panel (a) and
$6.5\times10^{-4}$ in panel (b). The plotted curves include the
additional effect of optimizing the parameters separately at each
cutoff.

\subsection{Robustness to noisy objective estimation}

\label{subsec:numerical_noise}

\begin{figure}[!htbp]
\centering
\includegraphics[width=0.9\columnwidth]{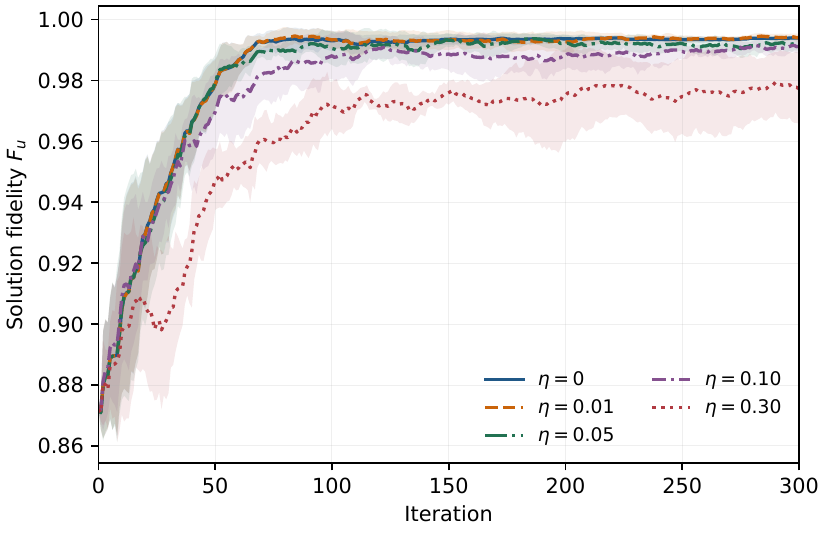}
\caption{Solution fidelity for the Gaussian source with noisy
objective estimates. Lines show the mean
over five runs and bands extend one sample standard deviation
on either side. All runs start from the same angles. We reuse the
five sequences of parameter perturbations across noise levels
and draw the objective errors independently.}
\label{fig:noise_robustness}
\end{figure}

We return to the off-center Gaussian source of
Eq.~\eqref{eq:numerical_gaussian_source} on a $31\times31$ grid.
We use the $K_0=4$ circuit from Fig.~\ref{fig:mode_ablation} with
three layers in $V$ and one in $U$, followed by the exact deterministic
QDST. The $R_y$ and controlled-$R_y$ gates have 69 trainable angles
in total. To model uncertainty in the
objective, we perturb its numerator and denominator independently
at each evaluation, with $\xi_S,\xi_D\sim\mathcal N(0,\eta^2)$.
The optimizer receives
\begin{equation}
 \widetilde J=-\frac{\widetilde S}{\widetilde D}
 =-\frac{\max\{0,S(1+\xi_S)\}}
         {\max\{10^{-14},D(1+\xi_D)\}} .
 \label{eq:noisy_objective}
\end{equation}
When neither lower bound in Eq.~\eqref{eq:noisy_objective} is active,
$\widetilde J=J(1+\xi_S)/(1+\xi_D)$. We hold the standard deviation
$\eta$ of the relative perturbations fixed throughout each run to test the
sensitivity of the
optimization to errors in $S$ and $D$. In the sampling analysis of
Sec.~\ref{subsec:measurement_cost}, $\epsilon_{\rm stat}$ bounds the
absolute error in one estimate of $J$ at fixed confidence. For a
given number of measurements, the variances of the estimates of $S$
and $D$ depend on the current variational state
[Appendix~\ref{app:sampling}]. A fixed $\eta$ therefore has no
unique conversion to a measurement count.

We optimize the circuit using simultaneous perturbation stochastic
approximation (SPSA). We evaluate $F_u$ directly from the resulting
state at each update. Figure~\ref{fig:noise_robustness} therefore
shows how errors in the objective affect training. The gates and
the final fidelity evaluation are ideal.

In the absence of noise, the mean fidelity rises from $0.8720$ to
$0.9939$. At $\eta=0.01$ the mean curve closely follows the
noiseless result and ends at $0.9941$. The final mean fidelity
remains above $0.99$ at both $\eta=0.05$ and $0.10$, reaching
$0.9918$ and $0.9912$, respectively. At $\eta=0.30$ the improvement
is slower and the spread across runs is larger. Even at this noise
level the final mean fidelity reaches $0.9773$, with individual
values between $0.9653$ and $0.9947$.

\section{Discussion}
\label{sec:discussion}

The present work focuses on the Poisson equation with homogeneous
Dirichlet boundary conditions, for which the discrete Laplacian is
diagonalized by the sine basis. The same framework can be adapted to
other boundary conditions by replacing the QDST with the corresponding
boundary-adapted spectral transform. For homogeneous Neumann boundary
conditions, the relevant eigenfunctions are cosine modes, and the
postselected construction can be modified by extracting the symmetric
Fourier component through $e^{ix}+e^{-ix}=2\cos x$. For periodic
boundary conditions, the eigenfunctions are Fourier modes, so the
transformation between spectral and physical representations can be
implemented directly by the QFT. In the pure Neumann and periodic
cases, the source must have zero coefficient in the constant mode,
and fixing the solution mean gives a unique solution. More general
boundary conditions, including Robin or mixed boundaries, may lead to
eigenfunctions containing both sine and cosine components. Such modes
can in principle be generated by coherently combining the symmetric
and antisymmetric Fourier branches. For example,
\begin{equation}
\begin{aligned}
 &\cos\theta\left(e^{ix}+e^{-ix}\right)
 -i\sin\theta\left(e^{ix}-e^{-ix}\right)\\
 &=\alpha\cos x+\beta\sin x,
\end{aligned}
\end{equation}
with $\alpha=2\cos\theta$ and $\beta=2\sin\theta$. For a general
Robin problem, the boundary conditions determine the allowed
wavenumbers and the coefficients of each mode. Therefore, the
precise spectral transform must be constructed for the boundary-value
problem under consideration.

On a rectangular grid with $N$ interior points in each of $d$
directions, a classical fast sine-transform solver computes all $N^d$
solution values in $O(dN^d\log N)$ arithmetic operations~\cite{938674}.
With $n=\log_2(N+1)$ and fixed variational layer counts, the trained
circuit prepares the variational solution state using $O(dn^2)$ gates
with the deterministic QDST. The truncated postselected circuit uses
$O\!\left(dn\log(dn/\epsilon)\right)$ gates per attempt for a
conditional QDST output within trace distance $\epsilon$ of its
full-QFT counterpart for the same input (Sec.~\ref{subsec:gate_complexity}). The
benchmarks here admit efficient classical solutions. Large grids with
correlations across coordinates, efficiently preparable sources, and a few
observables of interest provide a setting in which to test the benefit of this
polylogarithmic gate count. Our
variational formulation replaces the Hamiltonian simulation and phase
estimation used in fault-tolerant approaches based on eigenvalue
inversion~\cite{PDE_Cao_2013} with parameterized state preparation,
repeated measurements, and classical optimization. This makes a
small-scale implementation on near-term quantum hardware a natural
next step. An end-to-end comparison would also have to include training,
sampling, postselection, and the cost of reading out the requested observables.

More broadly, when a PDE admits an efficiently accessible spectral
representation and its solution is concentrated in a subset of modes,
this prior information can be incorporated directly into the
variational circuit. The circuit can devote most of its gates to the dominant
modes while allowing corrections outside that subspace. The QFT serves as a
primitive for
constructing the QDST and related boundary-adapted transforms, while
the two QDST implementations provide complementary choices between
deterministic operation and a lower gate count per attempt. In
addition, working in the eigenbasis simplifies the estimation of the
energy expectation because the discretized operator is diagonal with
analytically known eigenvalues. These features illustrate how the
known spectral structure of a differential operator can guide ansatz
design, basis transformation, and measurement. Extending this approach
to other elliptic equations and to more general PDEs with spectrally
compressible solutions is a natural direction for future work.

\begin{acknowledgments}
This work was supported by the National Natural Science Foundation of China
(Grant No.~92265208) and the Sichuan Science and Technology Program (Grant
No.~2025YFHZ0336). S.J. also acknowledges support from the Central
Government--Guided Local Science and Technology Development Fund (Grant No.
YDZJSX2025B010).
\end{acknowledgments}

\appendix
\section{Error bounds and measurement costs}
\label{app:qdst_bounds}

On LCU success, normalization divides the output amplitudes
by the square root of a possibly small probability. We derive
the cutoff in Eq.~\eqref{eq:qdst_cutoff_accuracy} by bounding
the error \emph{relative} to this factor. We then use the same
bound to analyze the returned state and the training objective.
The final subsection derives the measurement counts.

\subsection{Error of one truncated Fourier transform}
\label{app:fourier_error}

For vectors, $\|\cdot\|$ denotes the Euclidean norm. For a
linear map $B$, the operator norm
$\|B\|_{\rm op}=\sup_{\|z\|=1}\|Bz\|$ is the largest singular
value, and the trace norm $\|B\|_1$ is the sum of the singular
values.

Let $F_{M,t}$ denote the QFT on $n+1$ qubits with cutoff $t$
as in Sec.~\ref{subsec:truncation_accuracy}, where $M=2^{n+1}$.
We order the Hadamards from the most
to the least significant bit. Each controlled phase lies between
the Hadamards on its two qubits. We include the final bit reversal
at every cutoff, so $F_{M,n}=F_M$ of Eq.~\eqref{eq:qft_definition}.

Removing one controlled phase of angle $\varphi$ replaces
$\operatorname{diag}(1,1,1,e^{i\varphi})$ by the identity.
The operator norm of the difference is $2|\sin(\varphi/2)|$.
The surrounding gates preserve this norm because they are
unitary. We can thus omit the gates one at a time and sum
their errors by the triangle inequality. At separation $s$,
there are $n+1-s$ phases of angle $\pi/2^s$. Writing $e_t$
for the sum over omitted phases gives
\begin{equation}
 \|F_{M,t}-F_M\|_{\rm op}
 \le e_t\equiv\sum_{s=t+1}^{n}(n+1-s)\,2\sin\!\frac{\pi}{2^{s+1}}.
 \label{eq:aqft_bound}
\end{equation}
The same bound holds for the inverse since taking adjoints
preserves the operator norm. At $t=n$ the sum is empty and
$e_n=0$. For an explicit cutoff we use $2\sin(\varphi/2)\le
\varphi$ for the omitted phases, which gives
\[
 e_t\le\pi(n+1)\sum_{s=t+1}^{\infty}2^{-s}
      =\pi(n+1)2^{-t}.
\]

\subsection{Error and success probability in one dimension}
\label{app:one_lcu}

To combine the errors across coordinates, we first bound
the change in one corrected QDST and determine the norm
of its full-QFT output before normalization.

\subsubsection{The map associated with LCU success}

Write the two corrections in Eq.~\eqref{eq:fourier_ancilla_corrections}
as a single unitary controlled by the Fourier ancilla $a$,
\[
 C=|0\rangle\langle0|_a\otimes W_1^\dagger+
   |1\rangle\langle1|_a\otimes X^{\otimes n},
\]
where $W_1$ increments the data label modulo $N+1$.
For a data input $|z\rangle$, retain
the component with LCU flag $b=1$ in
Eq.~\eqref{eq:fourier_sum_difference} and apply $C$. This defines
the linear map
\begin{equation}
 K_t|z\rangle=
 C\,\frac{F_{M,t}-F_{M,t}^\dagger}{2}
        (|0\rangle_a\otimes W_1|z\rangle).
 \label{eq:one_success_map}
\end{equation}
For unit input, the squared output norm is the probability of $b=1$. Dividing
by the norm, when nonzero, gives the normalized joint state of
$a$ and the data on success.

Let $K_{\rm full}$ be the same map with $t=n$. Appending
$|0\rangle_a$, shifting the data, and applying $C$ preserve
norms. Equations~\eqref{eq:aqft_bound} and~\eqref{eq:one_success_map}
therefore give
\begin{align}
 \|K_t-K_{\rm full}\|_{\rm op}
 &\le \tfrac12\|F_{M,t}-F_M\|_{\rm op}
       +\tfrac12\|F_{M,t}^\dagger-F_M^\dagger\|_{\rm op}
 \nonumber\\[-2pt]
 &\le e_t .
 \label{eq:one_success_error}
\end{align}

\subsubsection{Cancellation of the redundant component}

We first show that the corrected output has zero amplitude on
the redundant data label $N$ for any input, even when the QFT
is truncated. Since both $W_1^\dagger$ and $X^{\otimes n}$
map $|0^n\rangle$ to $|N\rangle$, the controlled correction
satisfies
\[
\langle a,N|C=\langle a,0|=\langle a M/2|,
\qquad a=0,1,
\]
where the last equality follows from the joint register labeling
in Eq.~\eqref{eq:joint_fourier_label}. Thus, for either Fourier
outcome $a$ and any input label $0\leq k\leq N$,
Eq.~\eqref{eq:one_success_map} gives
\begin{align*}
&\langle a,N|K_t|k\rangle\\
=&\frac{1}{2}\langle a M/2|
(F_{M,t}-F_{M,t}^\dagger)
(|0\rangle_a\otimes W_1|k\rangle)\\
=&0.
\end{align*}
The last equality follows from the identity
\[
\langle a M/2|F_{M,t}
=\langle a M/2|F_{M,t}^\dagger
=\frac{1}{\sqrt{M}}\sum_{j=0}^{M-1}
(-1)^{aj}\langle j|,
\]
which holds for every cutoff $t$. Indeed, for the Fourier
labels $0$ and $M/2$, all bits except possibly the most
significant one are zero. The corresponding Fourier phases
are therefore determined entirely by the Hadamard gates
and are unaffected by the omission of controlled phase gates.
By linearity, both corrected branches remain in the physical
subspace for any spectral input, although their amplitudes
within this subspace may differ after truncation.

The same identity also shows that the redundant input
component makes no contribution to the successful output.
Taking the adjoint of the above identity for $a=0$ gives
\[
(F_{M,t}-F_{M,t}^\dagger)|0^{n+1}\rangle=0.
\]
Since the initial shift maps $|N\rangle$ to $|0^n\rangle$,
Eq.~\eqref{eq:one_success_map} immediately yields
\[
K_t|N\rangle=0.
\]

\subsubsection{Norm of the full-QFT output}

Let $P=\sum_{k=0}^{N-1}|k\rangle\langle k|$ project onto the
valid data labels. To compute the success probability with the
full QFT, it remains to consider $k<N$. In
Eq.~\eqref{eq:postselected_output}, the two corrections send
$j+1$ and $N-j$ to the same data label $j$. The relative
minus sign remains on the Fourier ancilla, giving
\[
 K_{\rm full}|k\rangle
 =\tfrac{i}{\sqrt2}|-\rangle_a\otimes
          \sum_{j=0}^{N-1}\mathcal S_{j,k}|j\rangle ,
 \qquad k<N ,
\]
where $|-\rangle=(|0\rangle-|1\rangle)/\sqrt2$.
The columns of the sine matrix $\mathcal S$ are orthonormal.
Combining this fact with the two identities at label $N$ gives
\begin{equation}
 \begin{aligned}
 (I_a\otimes P)K_t&=K_t=K_tP,\\
 K_{\rm full}^\dagger K_{\rm full}&=\tfrac12 P .
 \end{aligned}
 \label{eq:valid_success_isometry}
\end{equation}
The first line holds for every cutoff. Its left equality
specifies the output space, and its right equality lets us
restrict the input in the next step. The second line gives
$\|K_{\rm full}|z\rangle\|^2=\|P|z\rangle\|^2/2$ and
$\|K_{\rm full}\|_{\rm op}=1/\sqrt2$.

\subsection{Choosing the cutoff in \texorpdfstring{$d$}{d} dimensions}
\label{app:tensor_cutoff}

Return to the normalized spectral input $|y\rangle$ in
Sec.~\ref{subsec:truncation_accuracy}. Its valid weight is
$w=\|P^{\otimes d}|y\rangle\|^2=1-p_{\rm red}$.
The local circuits act on separate registers, so the component
with all LCU flags equal to one is
\[
 |v_t\rangle=K_t^{\otimes d}|y\rangle,\qquad
 p_t=\|\,|v_t\rangle\|^2 .
\]
Both $|v_t\rangle$ and $|v_{\mathrm{full}}\rangle$ retain
the Fourier ancillas and the data registers. We first bound
the error between these two joint states, thereby accounting
for all corrected Fourier branches simultaneously. The error
bound for the returned data state then follows by normalization
and partial trace over the Fourier ancillas. The subscript $\mathrm{full}$ again
means $t=n$.
Equation~\eqref{eq:valid_success_isometry} gives
\[
 p_{\rm full}=\langle y|(\tfrac12 P)^{\otimes d}|y\rangle
             =2^{-d}w ,
\]
recovering Eq.~\eqref{eq:d_dimensional_success_probability} even
when the input is entangled across coordinates.

The key is to bound the error in $|v_t\rangle$ in proportion
to $\sqrt{p_{\rm full}}$. By Eq.~\eqref{eq:valid_success_isometry},
we can replace $|y\rangle$ by $P^{\otimes d}|y\rangle$ in
both circuits. This vector has norm $\sqrt w$. Now write
$\Delta=K_t-K_{\rm full}$ and expand
$(K_{\rm full}+\Delta)^{\otimes d}$. Subtracting
$K_{\rm full}^{\otimes d}$ removes the term with no $\Delta$.
For $1\le r\le d$, there are $\binom dr$ terms with $r$
factors of $\Delta$. By Eqs.~\eqref{eq:one_success_error}
and~\eqref{eq:valid_success_isometry}, each has norm at most
$e_t^r\,2^{-(d-r)/2}$, since the operator norm of a tensor
product is the product of the individual norms.
The triangle inequality and the binomial formula give
\begin{align}
 \big\|\,|v_t\rangle-|v_{\rm full}\rangle\,\big\|
 &\le\sqrt w\sum_{r=1}^d\binom dr e_t^r\,2^{-(d-r)/2}
 \nonumber\\
 &=\sqrt{p_{\rm full}}\big[(1+\sqrt2\,e_t)^d-1\big].
 \label{eq:relative_success_vector}
\end{align}

We make the bracket at most $\epsilon/2$ to allow for a
factor of two when normalizing the states below. For
$0<\epsilon<1$, it suffices to have
$\sqrt2\,d e_t\le\epsilon/4$. Indeed, using $e^x-1\le2x$
for $0\le x\le1$ gives
\[
 (1+\sqrt2\,e_t)^d-1
 \le \exp(\sqrt2\,d e_t)-1
 \le 2\sqrt2\,d e_t\le\epsilon/2 .
\]
Substituting $e_t\le\pi(n+1)2^{-t}$ from
Appendix~\ref{app:fourier_error} yields the sufficient condition
\[
 \sqrt2\,\pi d(n+1)2^{-t}\le\epsilon/4
 \ \Longleftrightarrow\
 t\ge\log_2\!\frac{4\sqrt2\,\pi d(n+1)}{\epsilon}.
\]
We round up to an integer. If the result exceeds $n$, we
take $t=n$, where the error is exactly zero. This gives
$t_\epsilon$ in Eq.~\eqref{eq:qdst_cutoff_accuracy}. Thus for
$t\ge t_\epsilon$,
\begin{equation}
 \big\|\,|v_t\rangle-|v_{\rm full}\rangle\,\big\|
      \le \tfrac{\epsilon}{2}\sqrt{p_{\rm full}} .
 \label{eq:certified_success_vector}
\end{equation}
On a given grid one can also evaluate the finite sum in
Eq.~\eqref{eq:aqft_bound} and use any smaller cutoff for which
$(1+\sqrt2\,e_t)^d-1\le\epsilon/2$.

\subsection{Success probability, returned state, and fidelity}
\label{app:normalized_output}

We now use Eq.~\eqref{eq:certified_success_vector} to prove
Eqs.~\eqref{eq:relative_success_probability}
and~\eqref{eq:conditional_qdst_bound}. Take $t\ge t_\epsilon$.
If $w=0$, both success probabilities vanish by
Eq.~\eqref{eq:valid_success_isometry} and there is no conditional
state. In the following we assume $w>0$.

\subsubsection{Probability of LCU success}

The reverse triangle inequality gives
\[
 |\sqrt{p_t}-\sqrt{p_{\rm full}}|
 \le\big\|\,|v_t\rangle-|v_{\rm full}\rangle\,\big\|
 \le\tfrac{\epsilon}{2}\sqrt{p_{\rm full}} .
\]
Since $p_{\rm full}=2^{-d}w>0$, we can divide by
$\sqrt{p_{\rm full}}$. Both endpoints of the resulting interval
for $\sqrt{p_t/p_{\rm full}}$ are positive. Squaring gives
\[
 (1-\epsilon/2)^2\le p_t/p_{\rm full}\le(1+\epsilon/2)^2 ,
\]
which proves Eq.~\eqref{eq:relative_success_probability} and ensures
that the truncated circuit also succeeds with positive probability.

\subsubsection{Normalization and the Fourier outcomes}

Let $|\Phi_t\rangle=|v_t\rangle/\sqrt{p_t}$ be the normalized
joint state of the Fourier ancillas and the data after success
and coherent correction. Define $|\Phi_{\rm full}\rangle$
analogously. To separate the effect of normalization, write
\begin{align*}
 |\Phi_t\rangle-|\Phi_{\rm full}\rangle
 &=\left(\frac1{\sqrt{p_t}}-\frac1{\sqrt{p_{\rm full}}}\right)
       |v_t\rangle\\
 &\quad+\frac{|v_t\rangle-|v_{\rm full}\rangle}
                  {\sqrt{p_{\rm full}}}.
\end{align*}
The first term has norm
$|\sqrt{p_{\rm full}}-\sqrt{p_t}|/\sqrt{p_{\rm full}}$.
By the reverse triangle inequality this is at most the norm
of the second term. Hence
\[
 \big\|\,|\Phi_t\rangle-|\Phi_{\rm full}\rangle\,\big\|
 \le\frac{2\big\|\,|v_t\rangle-|v_{\rm full}\rangle\,\big\|}
          {\sqrt{p_{\rm full}}}
 \le\epsilon .
\]
In the last step the factor $\sqrt{p_{\rm full}}$ in
Eq.~\eqref{eq:certified_success_vector} cancels. This explains
why the cutoff holds even for arbitrarily small positive $w$.

To obtain the reduced data state, expand
$|\Phi_t\rangle$ in the computational basis of the Fourier
ancillas. Including each branch phase in $|\psi_{a,t}\rangle$,
we have
\[
 |\Phi_t\rangle=\sum_a\sqrt{\Pr(a\mid b=1^d)}\,
                         |a\rangle|\psi_{a,t}\rangle ,
\]
where only records of positive conditional probability enter.
Tracing out $a$ removes the cross terms because distinct
records are orthogonal. We obtain
\begin{equation}
 \begin{aligned}
 \rho_t&=\operatorname{Tr}_a\bigl(|\Phi_t\rangle\langle\Phi_t|\bigr)\\
       &=\sum_{a}\Pr(a\mid b=1^d)\,
             |\psi_{a,t}\rangle\langle\psi_{a,t}| .
 \end{aligned}
 \label{eq:branch_mixture}
\end{equation}
This is exactly the mixture in Sec.~\ref{subsec:truncation_accuracy}
obtained by measuring $a$, correcting each outcome, and
discarding the record. For the full QFT, the one-dimensional
action in Appendix~\ref{app:one_lcu} gives
\[
 |\Phi_{\rm full}\rangle=i^d|-\rangle^{\otimes d}
 \otimes|\psi_{\rm phys}\rangle,\qquad
 \rho_{\rm full}=|\psi_{\rm phys}\rangle\langle\psi_{\rm phys}|.
\]

\subsubsection{Trace distance and solution fidelity}

For a traceless Hermitian operator $X$,
$\tfrac12\|X\|_1=\max_{0\le E\le I}|\operatorname{Tr}(EX)|$.
Indeed, the positive and negative parts of $X$ each have trace
$\|X\|_1/2$. For $0\le E\le I$, the contribution of each part
lies between zero and this value. Projecting onto the positive
eigenspace attains the bound. Every measurement effect $E$ on the data can
also be implemented on the joint state as $I_a\otimes E$.
Taking the maximum over data measurements thus gives at most
the trace distance of the joint states.

For normalized vectors $|r\rangle$ and $|s\rangle$, the
trace distance of their projectors is at most
$\|\,|r\rangle-|s\rangle\|$. To see this, write
\[
 |r\rangle\langle r|-|s\rangle\langle s|
 =(|r\rangle-|s\rangle)\langle r|
  +|s\rangle(\langle r|-\langle s|).
\]
Each term has trace norm $\|\,|r\rangle-|s\rangle\|$, since
the trace norm of an outer product is the product of the two
vector norms. Applying both inequalities gives
\begin{align}
 \tfrac12\|\rho_t-\rho_{\rm full}\|_1
 &\le\tfrac12\big\|\,|\Phi_t\rangle\langle\Phi_t|
        -|\Phi_{\rm full}\rangle\langle\Phi_{\rm full}|\,\big\|_1
 \nonumber\\
 &\le\big\|\,|\Phi_t\rangle-|\Phi_{\rm full}\rangle\,\big\|
 \le\epsilon .
 \label{eq:proof_data_trace}
\end{align}
This proves Eq.~\eqref{eq:conditional_qdst_bound} for the
corrected data state including all Fourier outcomes.

In particular, take $E=|u_{\rm ref}\rangle\langle u_{\rm ref}|$,
the projector onto the normalized discrete solution on the data
register in Sec.~\ref{subsec:qdst_truncation_numerics}. By
Eq.~\eqref{eq:numerical_truncated_objective},
\begin{equation}
 \begin{aligned}
 \big|F_u^{(t)}-F_u^{(\rm full)}\big|
 &=\big|\operatorname{Tr}[E(\rho_t-\rho_{\rm full})]\big|\\
 &\le\tfrac12\|\rho_t-\rho_{\rm full}\|_1
 \le\epsilon .
 \end{aligned}
 \label{eq:fidelity_change}
\end{equation}
This comparison holds at the same variational parameters.
We next consider what happens when the parameters are trained
using the truncated circuit.

\subsection{Error in the objective before and after training}
\label{app:objective_error}

\subsubsection{Uniform bound for the Poisson objective}

Training uses the joint probability in
Eq.~\eqref{eq:truncated_objective}. The unnormalized vector
$|v_t\rangle$ is convenient here because it already includes the
amplitude for LCU success. On its Fourier and data registers
let $P_f=I_a\otimes |f_{\rm ext}\rangle\langle f_{\rm ext}|$.
Then
\[
 \langle\mathcal M_f\rangle_t=\|P_f|v_t\rangle\|^2 .
\]
For $p_t>0$, substituting $|v_t\rangle=\sqrt{p_t}|\Phi_t\rangle$
and using Eq.~\eqref{eq:branch_mixture} gives
$p_t\langle f_{\rm ext}|\rho_t|f_{\rm ext}\rangle$.
In particular,
$2^d\langle\mathcal M_f\rangle_{\rm full}
=w|\langle f_{\rm ext}|\psi_{\rm phys}\rangle|^2=S$
when $w>0$. If $w=0$, both joint probabilities and $S$ vanish.

Take $t\ge t_\epsilon$. Factor the difference of the two
squared projected norms. The difference of the norms in
absolute value is at most
$\|\,|v_t\rangle-|v_{\rm full}\rangle\|$ by the reverse triangle
inequality and $\|P_f\|_{\rm op}=1$. Their sum is at most
$\sqrt{p_t}+\sqrt{p_{\rm full}}$. Equations~\eqref{eq:certified_success_vector}
and~\eqref{eq:relative_success_probability} therefore give
\begin{align*}
 &|\langle\mathcal M_f\rangle_t-\langle\mathcal M_f\rangle_{\rm full}|\\
 &\quad\le\big\|\,|v_t\rangle-|v_{\rm full}\rangle\,\big\|
                   (\sqrt{p_t}+\sqrt{p_{\rm full}})\\
 &\quad\le(\epsilon/2)(2+\epsilon/2)p_{\rm full}.
\end{align*}
Multiplying by $2^d/D(y)$ cancels the factor $2^{-d}$
in $p_{\rm full}$. Since $w\le1$ and $D(y)\ge1$, we obtain
\[
 |J_t(y)-J(y)|
 \le\frac{w}{D(y)}(\epsilon+\epsilon^2/4)
 \le\epsilon+\epsilon^2/4 .
\]
This proves Eq.~\eqref{eq:truncated_objective_bound} for every
normalized spectral input.

\subsubsection{What optimization of the truncated objective guarantees}

Let $\delta=\epsilon+\epsilon^2/4$. Suppose training returns
$|\widehat y\rangle$ with $J_t(\widehat y)\le\inf_y J_t(y)+\xi$,
where $\xi\ge0$ and both infima below are over the same
variational family. Applying the uniform bound first at the
returned input and then over the entire family gives
\begin{align*}
 J(\widehat y)&\le J_t(\widehat y)+\delta\\
 &\le\inf_y J_t(y)+\xi+\delta\\
 &\le\inf_y J(y)+\xi+2\delta .
\end{align*}
This result allows an imperfect ansatz and makes no assumption
about the optimization path.

For convergence to the Poisson solution, fix the grid and source
and suppose the family can represent the exact solution direction.
Then $J(\widehat y)$ tends to the unrestricted minimum in
Eq.~\eqref{eq:objective_lower_bound} as $\epsilon,\xi\to0$.
By Eq.~\eqref{eq:objective_optimal_direction}, the minimizing
deterministic output is unique up to a phase. In the joint output
space this direction is
\[
 |0^d\rangle_a\otimes|u_{\rm ref}\rangle .
\]
The squared overlap of the trained deterministic output with
this direction must tend to one. Indeed, for any fixed
$0<c<1$, consider all unit vectors in the joint space whose squared
overlap with the solution is at most $1-c$. They form a closed
subset of a finite-dimensional unit sphere. This set is compact
and excludes every minimizer. Since the denominator is positive,
the objective is continuous and attains a strictly larger
minimum on this set. The trained output must therefore
eventually have squared overlap greater than $1-c$.

By Eq.~\eqref{eq:physical_redundant_decomposition}, this squared
overlap is zero for $w=0$. For $w>0$ it equals
\[
 w\,|\langle u_{\rm ref}|\psi_{\rm phys}\rangle|^2
 =w F_u^{(\rm full)}
\]
at the trained input. Both factors lie in $[0,1]$, so both
tend to one. In particular, $w$ is eventually positive.
Applying Eq.~\eqref{eq:fidelity_change} at each such trained
input gives $F_u^{(t)}\to1$ for the actual postselected output.
This last conclusion requires the stated representability
and training assumptions.

\subsection{Measurements for one objective evaluation}
\label{app:sampling}

Fix the spectral input and use independent circuit preparations.
Choose a tolerance $0<\epsilon_{\rm stat}<1$. We require the
absolute statistical error in one objective estimate to be at
most $\epsilon_{\rm stat}$ with probability at least $1-\zeta$,
where $0<\zeta<1$ is fixed. We allocate at most $\zeta/2$
failure probability to the numerator and $\zeta/2$ to the
denominator. We first derive Eq.~\eqref{eq:objective_measurement_cost}
and then show how postselection changes the counting of samples.

\subsubsection{Deterministic QDST}

Let $\widehat S$ be the mean of $M_S$ binary source tests.
Let $\widehat D$ be the mean of $M_D$ independent samples of
the diagonal entry $L$ defined in Sec.~\ref{subsec:measurement_cost}.
For $J=-S/D$ and $\widehat J=-\widehat S/\widehat D$, the identity
\[
 \frac{\widehat S}{\widehat D}-\frac{S}{D}
 =\frac{\widehat S-S}{\widehat D}
   +\frac{S(D-\widehat D)}{D\widehat D}
\]
separates the two measurement errors. Each measurement of the
spectral input returns a value $L\ge1$ by
Eqs.~\eqref{eq:eigenvalue_bounds} and~\eqref{eq:extended_spectral_operator}.
Thus both its mean $D$ and its sample mean $\widehat D$ are at
least one. Using also $0\le S\le1$ gives the inequality of
Sec.~\ref{subsec:measurement_cost},
\begin{align}
 |\widehat J-J|
 &\le\frac{|\widehat S-S|}{\widehat D}
       +\frac{S}{\widehat D}\frac{|\widehat D-D|}{D}\nonumber\\
 &\le |\widehat S-S|+\frac{|\widehat D-D|}{D}.
 \label{eq:proof_ratio}
\end{align}
We bound each term by $\epsilon_{\rm stat}/4$ as in the main text.
These tolerances leave room for the larger numerator bound
in the postselected case. The two sample means are unbiased and
\[
 \operatorname{Var}(\widehat S)=\frac{S(1-S)}{M_S}\le\frac1{4M_S},
 \qquad
 \operatorname{Var}(\widehat D)=\frac{\operatorname{Var}(L)}{M_D}.
\]
Chebyshev's inequality gives
\begin{align*}
 \Pr\!\left(|\widehat S-S|>\tfrac{\epsilon_{\rm stat}}4\right)
 &\le\frac{4}{M_S\epsilon_{\rm stat}^2},\\
 \Pr\!\left(\frac{|\widehat D-D|}{D}>\tfrac{\epsilon_{\rm stat}}4\right)
 &\le\frac{16\operatorname{Var}(L)}
              {M_DD^2\epsilon_{\rm stat}^2}.
\end{align*}
By the union bound, both tolerances hold with probability at least
$1-\zeta$ if each upper bound is at most $\zeta/2$. It suffices to take
\begin{align}
 M_S&=\left\lceil\frac{8}{\zeta\epsilon_{\rm stat}^2}\right\rceil,
 \nonumber\\
 M_D&=\max\!\left\{1,\left\lceil
 \frac{32\operatorname{Var}(L)}{\zeta D^2\epsilon_{\rm stat}^2}
 \right\rceil\right\}.
 \label{eq:proof_separate_counts}
\end{align}
The count for $D$ depends on the spectral input. If the relative
variance is unknown, any upper bound on it may be used in
Eq.~\eqref{eq:proof_separate_counts}. For example, if $L_{\max}$
is the largest diagonal entry, then $L^2\le L_{\max}L$ and
$\operatorname{Var}(L)/D^2\le L_{\max}/D-1\le L_{\max}-1$.
When $\operatorname{Var}(L)=0$, one sample gives $D$ exactly. These counts
establish Eq.~\eqref{eq:objective_measurement_cost},
\[
 M_S+M_D=O\!\left[\frac{1}{\epsilon_{\rm stat}^2}
       \left(1+\frac{\operatorname{Var}(L)}{D^2}\right)\right].
\]

\subsubsection{Postselected QDST}

The denominator uses the same spectral measurements, so the choice
of $M_D$ in Eq.~\eqref{eq:proof_separate_counts} still applies.
For the numerator, $M_S$ now counts LCU successes. Assume
$w>0$ and $t\ge t_\epsilon$.
Equation~\eqref{eq:relative_success_probability} ensures $p_t>0$ and
\[
 2^d p_t\le(1+\epsilon/2)^2w\le9/4 .
\]
Thus the scale of the numerator stays bounded as $d$ increases.

Let $s_t=\langle f_{\rm ext}|\rho_t|f_{\rm ext}\rangle$ be the
probability of passing the source test conditional on LCU success.
Repeat the circuit until $M_S$ successes have occurred. Record the
total number $R$ of attempts and the fraction $\bar X$ of successful
outputs that pass the source test. Then $\widehat p_t=M_S/R$ and
$\widehat p_t\bar X$ is the fraction of all attempts passing both
tests. In particular, the true and estimated numerators are
\[
 S_t=2^dp_ts_t,\qquad \widehat S_t=2^d\widehat p_t\bar X .
\]

We must control fluctuations in both $\bar X$ and $R$ because
the number of attempts is random. Each successful preparation
supplies an independent binary source test with mean $s_t$.
Thus $\operatorname{Var}(\bar X)=s_t(1-s_t)/M_S\le1/(4M_S)$.
The waiting time for each successive LCU success is geometric with
mean $1/p_t$ and variance $(1-p_t)/p_t^2$. Adding the $M_S$
independent waiting times gives
\[
 \mathbb E[R]=\frac{M_S}{p_t},\qquad
 \operatorname{Var}(R)=\frac{M_S(1-p_t)}{p_t^2}.
\]
Since we stop after a fixed number of successes, the ratio
$\widehat p_t=M_S/R$ can be biased. Its relative error can
still be controlled because $p_t/\widehat p_t=p_t R/M_S$
has mean one and variance $(1-p_t)/M_S$.
For any $0<\gamma<1$, Chebyshev's inequality gives
\begin{align*}
 \Pr\!\left(|\bar X-s_t|>\gamma\right)&\le\frac{1}{4M_S\gamma^2},\\
 \Pr\!\left(\left|\frac{p_tR}{M_S}-1\right|>\frac{\gamma}{2}\right)
 &\le\frac{4}{M_S\gamma^2}.
\end{align*}
The tolerance $\gamma/2$ accounts for taking the reciprocal.
When $|p_tR/M_S-1|\le\gamma/2$,
\[
 \left|\frac{\widehat p_t}{p_t}-1\right|
 =\frac{|1-p_tR/M_S|}{p_tR/M_S}
 \le\frac{\gamma/2}{1-\gamma/2}\le\gamma .
\]
When both tolerances hold, $0\le\bar X\le1$ gives
\begin{align*}
 |\widehat S_t-S_t|
 &=2^dp_t\left|
 \left(\frac{\widehat p_t}{p_t}-1\right)\bar X
                  +(\bar X-s_t)\right|\\
 &\le 2^dp_t(\gamma+\gamma)\\
 &=2\gamma\,2^dp_t\le \tfrac92\gamma .
\end{align*}
Taking $\gamma=\epsilon_{\rm stat}/18$ makes this error at most
$\epsilon_{\rm stat}/4$. For example,
$M_S=\lceil16/(\zeta\gamma^2)\rceil$ bounds each of the two failure
probabilities by $\zeta/4$. Together with the denominator bound,
all three tolerances then hold with probability at least $1-\zeta$.

Here the numerator is a scaled joint probability, so
$0\le S_t\le 9/4$. Applying the first line of
Eq.~\eqref{eq:proof_ratio} to
$\widehat J_t=-\widehat S_t/\widehat D$ and $J_t=-S_t/D$ yields
\begin{align*}
 |\widehat J_t-J_t|
 &\le |\widehat S_t-S_t|+\tfrac94\frac{|\widehat D-D|}{D}\\
 &\le \tfrac{13}{16}\epsilon_{\rm stat}<\epsilon_{\rm stat}.
\end{align*}
Thus at fixed confidence the sufficient counts for either circuit are
\begin{align}
 M_S&=O(\epsilon_{\rm stat}^{-2}),\nonumber\\
 M_D&=O\!\left(1+
 \frac{\operatorname{Var}(L)}{D^2\epsilon_{\rm stat}^2}\right).
 \label{eq:proof_count_scaling}
\end{align}
The deterministic circuit uses $M_D+M_S$ preparations.
Postselection requires $M_D+M_S/p_t$ preparations on average,
including unsuccessful attempts. This distinction accounts for
the repetition cost in Sec.~\ref{subsec:gate_complexity}.
Finally, combining the statistical error with the uniform bound in
Eq.~\eqref{eq:truncated_objective_bound} gives,
with probability at least $1-\zeta$,
\[
 |\widehat J_t-J|\le\epsilon_{\rm stat}+\epsilon+\epsilon^2/4 .
\]

\end{document}